\documentclass{JFM-FLM_Au}

\usepackage{orcidlink}
\newcommand{\orcidauthor}[2]{%
    \orcidlink{#2}\ #1
    \url{https://orcid.org/#2}%
}
\usepackage{bm} 

\usepackage{subfig}

\lefttitle{E. Kracht and others}
\righttitle{Journal of Fluid Mechanics}

\title{Characterization of mean-flow-based controllability modes as basis functions for velocity fluctuations in turbulent channel flow}

\author{Erick Kracht\aff{1}, André V.G. Cavalieri\aff{3} \and Benjamín Herrmann\aff{1}\aff{2}}

\affiliation{\aff{1}Department of Mechanical and Metallurgical Engineering, Pontificia Universidad Católica de Chile, Av. Vicuña Mackenna 4860, Santiago, Chile
\aff{2}Department of Hydraulic and Environmental Engineering, Pontificia Universidad Católica de Chile, Av. Vicuña Mackenna 4860, Santiago, Chile
\aff{3}Divisão de Engenharia Aeronáutica, Instituto Tecnológico de Aeronáutica, São José dos Campos 12228-900, Brazil}

\corresau{Erick Kracht, ekrachtg@estudiante.uc.cl}

\begin{document}
\maketitle

\begin{abstract}
Mean-flow-based controllability modes define equation-based subspaces for turbulent fluctuations, but the extent to which projections onto these subspaces preserve observed turbulence statistics remains incompletely characterized. 
We quantify the statistical content retained when direct numerical simulation (DNS) velocity fluctuations in turbulent channel flow at $\Rey_\tau\approx180$, $550$, and $1000$ are projected onto controllability modes obtained from energy-weighted Orr--Sommerfeld/Squire Gramians. Molecular viscosity and Cess eddy-viscosity formulations are compared under the same full-state white-noise excitation assumption. Two mode-selection strategies are considered: uniform allocation across wavenumber pairs and global controllability eigenvalue ranking, with proper orthogonal decomposition (POD) providing a data-driven reference. The analysis examines retained kinetic energy, component-wise spatial energy spectra, global modal allocation, and streamwise-velocity wave speed distributions at representative wavelength pairs. Under global ranking, the Cess-based subspaces generally retain more DNS energy and reproduce the wall-normal and spanwise velocity spectra more accurately, although the improvement is not uniform across velocity components, wall-normal locations, or spatial scales. The Cess profile also redistributes selected modes towards wavenumber pairs overlapping energetic DNS regions, while the wave speed projections show improved near-wall localization but comparable agreement for the larger-scale pair. 
These results establish how effective-viscosity modelling and modal selection influence the statistical representation capacity of mean-flow-based controllability subspaces.
\end{abstract}



\section{Introduction}
\label{sec:headings}


The ability to understand, predict and control complex fluid flows is central to applications involving aerodynamic forces, mixing enhancement, noise mitigation, energy conversion, transportation and biomedical technologies~\citep{gadelhak1989amr}. These objectives are particularly challenging in turbulent flows, whose nonlinear, chaotic, and multiscale dynamics generally require a very large number of degrees of freedom for their direct representation ~\citep{brunton2015amr}. Modal decompositions provide a practical route for reducing this complexity by identifying coherent structures that retain the most relevant energetic or dynamical features of the flow~\citep{taira2017aiaa, taira2020aiaa}. 

Modal bases may be extracted from flow data or derived from the governing equations. Proper orthogonal decomposition (POD) provides the optimal low-rank representation of the energy of a given dataset under an inner product. Its construction, however, requires sufficiently rich and spatially resolved data, and broadband turbulent dynamics may require a comparatively large number of modes to be represented accurately~\citep{rowley2017arfm}. Spectral proper orthogonal decomposition (SPOD) extends this statistical description to stationary flows by identifying coherent structures at individual frequencies. By contrast, equation-based bases can be constructed from the linearized Navier--Stokes equations using only a steady or mean reference flow, making them attractive when complete space-time datasets are unavailable or prohibitively expensive to obtain.

Among equation-based approaches, resolvent analysis treats the linearized governing equations as an input-output system and quantifies the amplification of harmonic forcing at given wavenumber frequency combinations. This formulation exposes the non-normal amplification mechanisms associated with shear and advection and yields hierarchically ordered forcing and response modes~\citep{trefethen1993science, schmid2007arfm,mckeon2017jfm, jovanovic2021arfm}. The relationship between resolvent analysis and data-driven spectral decompositions was formalized by \citet{towne2018jfm}, who showed that SPOD and resolvent response modes coincide when the corresponding resolvent expansion coefficients are uncorrelated. This result provides a direct connection between coherent structures identified from flow statistics and amplification mechanisms predicted from the linearized equations.

A complementary description that accounts for the response over all frequencies follows from the sustained response of a stable linear system to stochastic excitation. The controllability Gramian characterizes the state covariance generated by a white-in-time input model. Under full-state stochastic excitation, its eigenvectors define empirical orthogonal functions (EOFs), which form an orthonormal and hierarchically ranked basis of the response structures accounting for the largest fractions of sustained variance~\citep{farrell1993pof, farrell2001jas,bagheri2009jfm, dergham2011pof}. In the present work, these EOFs are referred to as controllability modes and constitute the basis used for turbulent flow reconstruction. The corresponding forcing side stochastic optimals belong to the dual problem and are not considered here. Since the controllability Gramian can also be written as a frequency integral involving the resolvent operator, its eigenvectors aggregate the response amplification produced over all frequencies~\citep{zhou1999ijrnc, farrell2001jas, dergham2011pof}.

The fact that controllability modes are equation-driven and obtained from a Gramian that accounts for the system response over all frequencies has motivated their use in reconstruction and reduced-order modelling. \citet{cavalieri2022prf} demonstrated that controllability modes can provide stable and physically meaningful Galerkin bases for reduced-order modelling of turbulent plane Couette flow. More recently, \citet{herrmann2023jfm} employed mean-flow-based controllability modes for state reconstruction from sparse measurements in a minimal turbulent channel, obtaining performance comparable to data-driven modal bases without requiring a complete snapshot dataset. These studies established the potential of controllability modes as basis functions, but did not systematically characterize which regions of wavenumber space they represent, how their reconstruction performance varies with Reynolds-number, or how their hierarchy is modified by the turbulence modelling incorporated into the linear operator.

A central difficulty in linear analysis about a turbulent mean flow is that the mean state is maintained by Reynolds stresses whose fluctuating and nonlinear effects are not explicitly represented by the unclosed linearized equations. Eddy viscosity closures have long been used to model part of this missing influence. Early work demonstrated that such closures could improve linear descriptions of organized fluctuations about turbulent mean profiles~\citep{reynolds1972jfm}. Eddy viscosity was subsequently incorporated into mean-flow-linearized models of wall-bounded turbulence to study transient growth and the response to harmonic and stochastic excitation across inner and outer scales~\citep{delalamo2006jfm,cossu2009jfm,pujals2009pof,hwang2010jfm}. These studies showed that relatively simple linear models can recover characteristic turbulent length scales and amplification mechanisms when the influence of the background turbulence is represented through an effective viscosity.

More recent studies have examined both the benefits and limitations of eddy viscosity enhanced operators in greater detail. The inclusion of eddy viscosity has been shown to improve the spatial localization, spectral distribution, and agreement of resolvent response modes with coherent structures extracted from DNS~\citep{morra2019jfm,morra2021jfm,symon2023prf}. Energy budget analyses provide a physical interpretation of this improvement. For dominant energy-producing streaks, molecular dissipation alone is insufficient to balance the energy extracted from the turbulent mean, with nonlinear interactions transferring the excess energy to other scales. \citet{symon2021jfm} showed that a Cess eddy viscosity model can reproduce this net energy loss reasonably well, which helps explain its effectiveness for these energetic structures. However, because the eddy viscosity correction represents nonlinear interactions primarily through additional dissipation, it does not reproduce the globally conservative redistribution of energy among scales and is therefore less effective for structures that receive energy through nonlinear transfer. Beyond the dissipative effects of eddy viscosity, \citet{vonsaldern2023aiaa} examined the consistency of turbulence closures in linearized mean-flow models. For a turbulent jet, they showed that mean eddy viscosity models can yield resolvent modes in good agreement with SPOD, while accounting for eddy viscosity fluctuations did not improve the modelled coherent Reynolds stresses. Their findings highlight the importance of assessing the closure formulation itself, rather than assuming that additional modelling complexity necessarily improves the representation of coherent structures.

This limitation also suggests that the effect of the closure should not be expected to remain uniform throughout the flow. Modal-based analyses of spectral coherence and energetics have shown that the performance of eddy viscosity enhanced linear models depends on wall-normal location and spatial scale, as well as on the statistical quantity or flow feature being represented ~\citep{abootorabi2023jfm,holford2024colourjfm}. Consistently, optimized resolvent formulations indicate that the eddy viscosity correction required to obtain the best agreement with reference data may itself depend on wavelength, with a particularly strong sensitivity to the spanwise scale ~\citep{ying2024jfm}. These results motivate assessing not only whether an eddy viscosity model improves global reconstruction, but also how it modifies the modal hierarchy and the spatial scales, velocity components, and wall-normal regions represented by the resulting basis.

Modifying the linear operator through an eddy viscosity closure and modelling the statistics of the effective nonlinear forcing are, however, distinct and complementary approaches. The nonlinear forcing in turbulent flows is generally neither spatially nor temporally white, and structured or coloured forcing may remain necessary even when an eddy viscosity model is included~\citep{zare2017jfm,morra2021jfm,gupta2021jfm}. Related stochastic mean-flow-based formulations have also been proposed to represent unresolved nonlinear transport and diffusion in turbulent channel flow~\citep{towne2020jfm,tissot2021jfm}. Although these formulations differ from the controllability Gramian construction considered here, they reinforce the broader conclusion that the performance of a linear model depends jointly on the operator and on the statistical representation of the unresolved nonlinear dynamics. 

Previous studies have shown that eddy viscosity can improve mean-flow-based representations of wall-bounded turbulence, but that its benefits are not necessarily uniform across scales, velocity components, wall-normal locations, or forcing models. Although previous work has demonstrated the potential of controllability modes for reconstructing fluctuations from minimal-channel DNS \citep{herrmann2023jfm}, the spatial and temporal statistics retained by projections onto these equation-based subspaces remain insufficiently characterized. In particular, it remains unclear how the inclusion of an eddy viscosity closure affects both the statistical representation of turbulent fluctuations and the allocation of a fixed modal budget across wavenumber space. 

The present work addresses this gap by characterizing the statistics retained when DNS velocity fluctuations are projected onto controllability modes obtained from Orr--Sommerfeld/Squire operators linearized about the turbulent mean velocity profile, with and without a Cess eddy viscosity model, for turbulent channel flows at $\Rey_\tau\approx180$, $550$, and $1000$. The modes are evaluated as equation-based basis functions, with POD providing a data-driven reference for reconstruction performance. Two mode-selection strategies are considered: a uniform allocation retaining the same number of modes for every wavenumber pair and a global selection based on the controllability eigenvalue ranking. Their representational capacity is assessed through global kinetic energy retention, component-wise spatial energy spectra, the distribution of selected modes across wavenumber space, and streamwise wave speed distributions obtained from projected DNS time series. The contribution is a systematic characterization of how these statistical features depend on the modal subspace, the effective-viscosity formulation, and the allocation of modes across wavenumber space, rather than a prediction of turbulence statistics from independently evolved reduced-order dynamics.

 
The remainder of the paper is organized as follows. Section~2 reviews the mean-flow-linearized model and the controllability Gramian formulation for completeness. Section~3 describes the construction and selection of the modal bases, the reference DNS datasets, and the reconstruction metrics. Section~4 presents the results and discussion, and Section~5 offers our main conclusions.

\section{Mean-flow-linearized model and controllability modes}
\label{sec:mathematical_model}

This section introduces the equation-based framework used to construct the modal bases considered throughout the paper. We first formulate the mean-flow-linearized dynamics using generalized Orr--Sommerfeld/Squire operators that accommodate a wall-normal dependent effective viscosity. We then introduce the kinetic energy inner product and define the controllability modes as the eigenvectors of the corresponding energy weighted controllability Gramian. The numerical implementation, the DNS databases, and the procedures used to assemble and compare truncated bases are described separately in \S\ref{sec:methodology}.

\subsection{Mean-flow-linearized Orr--Sommerfeld/Squire model}
\label{sec:ossq_model}

We consider incompressible plane channel flow between two parallel walls, with $x$, $y$, and $z$ denoting the streamwise, wall-normal, and spanwise coordinates, respectively. Lengths and velocities are nondimensionalized by the channel half-height $h$ and a bulk velocity $U_{\mathrm{bulk}}$, such that
\begin{equation}
    Re
    =
    \frac{U_{\mathrm{bulk}}h}{\nu},
\end{equation}
where $\nu$ is the molecular kinematic viscosity. The turbulent mean velocity is assumed to be parallel and homogeneous in the wall-parallel directions,
\begin{equation}
    \bm{U}(y)
    =
    U(y)\bm{e}_x.
\end{equation}

The velocity and pressure fields are decomposed into the mean state and fluctuations,
\begin{equation}
    \bm{u}_{\mathrm{tot}}
    =
    \bm{U}
    +
    \bm{u},
    \qquad
    p_{\mathrm{tot}}
    =
    P
    +
    p.
    \label{eq:mean_fluctuation_decomposition}
\end{equation}
After linearization about $\bm{U}$, the fluctuation dynamics are modelled as
\begin{equation}
\begin{aligned}
    \nabla\cdot\bm{u}
    &=
    0,
    \\
    \frac{\partial\bm{u}}{\partial t}
    +
    U\frac{\partial\bm{u}}{\partial x}
    +
    vU'\bm{e}_x
    &=-\frac{1}{\rho}
    \nabla p
    +
    \nabla\cdot
    \left[
        \nu_{\mathrm{e}}(y)
        \left(
            \nabla\bm{u}
            +
            \nabla\bm{u}^{T}
        \right)
    \right]
    + \bm{f}_b,
\end{aligned}
\label{eq:variable_viscosity_lns}
\end{equation}
where $U'=dU/dy$, $\nu_{\mathrm{e}}(y)$ is the nondimensional total effective viscosity and $\bm{f}_b$ represents an external body-force term
acting on the velocity fluctuations. The effective viscosity is written as
\begin{equation}
    \nu_{\mathrm{e}}(y)
    =
    \frac{1}{Re}
    \nu_{\mathrm{tot}}^{+}(y),
    \qquad
    \nu_{\mathrm{tot}}^{+}(y)
    =
    1+\frac{\nu_t(y)}{\nu},
    \label{eq:effective_viscosity}
\end{equation}
where $\nu_t$ denotes the turbulent eddy viscosity. The molecular viscosity operator follows from $\nu_t=0$, for which $\nu_{\mathrm{e}}=1/Re$ is constant.

For the eddy viscosity enhanced formulation, the total viscosity is obtained from the Cess profile~\citep{cess1958rep}. Since the wall-normal coordinate is nondimensionalized by the channel half-height and the origin is located at the channel centreline, the walls correspond to $y=\pm1$ and the profile is defined over $y\in[-1,1]$ as
\begin{equation}
\begin{gathered}
    \nu_{\mathrm{tot}}^{+}(y)
    =
    \frac{1}{2}
    \left[
        1
        +
        \frac{\kappa^2\Rey_\tau^2}{9}
        (1-y^2)^2
        (1+2y^2)^2
        \left\{
            1-
            \exp
            \left[
                \frac{\Rey_\tau}{A}
                \left(
                    |y|-1
                \right)
            \right]
        \right\}^{2}
    \right]^{1/2}
    +
    \frac{1}{2},
\end{gathered}
\label{eq:cess_profile}
\end{equation}
with constants $\kappa=0.426$ and $A=25.4$, following the coefficients adopted by \citet{delalamo2006jfm} and \citet{pujals2009pof}.

Because the geometry and mean flow are invariant in $x$ and $z$, the fluctuations can be decomposed into independent Fourier components. For each wavenumber pair $(\alpha,\beta)$,
\begin{equation}
\begin{aligned}
    v(x,y,z,t)
    &=
    \hat{v}(y,t)
    \exp\left[
        \mathrm{i}
        \left(
            \alpha x+\beta z
        \right)
    \right],
    \\
    \eta(x,y,z,t)
    &=
    \hat{\eta}(y,t)
    \exp\left[
        \mathrm{i}
        \left(
            \alpha x+\beta z
        \right)
    \right],
\end{aligned}
\label{eq:fourier_v_eta}
\end{equation}
where
\begin{equation}
    \eta
    =
    \frac{\partial u}{\partial z}
    -
    \frac{\partial w}{\partial x}
\end{equation}
is the wall-normal vorticity. The body-force term is decomposed using the same Fourier basis,
\begin{equation}
    \bm{f}_b(x,y,z,t)
    =
    \hat{\bm{f}}_b(y,t)
    \exp\left[
        \mathrm{i}
        \left(
            \alpha x+\beta z
        \right)
    \right],
\end{equation}
where $\hat{\bm{f}}_b = [\hat{f}_x,\hat{f}_y,\hat{f}_z]^T$ contains the Fourier coefficients of the body-force components.

Introducing the differential operators
\begin{equation}
    D
    =
    \frac{\mathrm{d}}{\mathrm{d}y},
    \qquad
    k^2
    =
    \alpha^2+\beta^2,
    \qquad
    \Delta
    =
    D^2-k^2,
\end{equation}
the pressure can be eliminated from the Fourier-transformed momentum equations to obtain the generalized Orr--Sommerfeld/Squire formulation. Under this transformation, the body-force components give rise to the forcing terms
\begin{equation}
\begin{aligned}
    \hat{g}_{OS}
    &=
    -\mathrm{i}\alpha D\hat{f}_x
    -
    k^2\hat{f}_y
    -
    \mathrm{i}\beta D\hat{f}_z,
    \\
    \hat{g}_{SQ}
    &=
    \mathrm{i}\beta\hat{f}_x
    -
    \mathrm{i}\alpha\hat{f}_z.
\end{aligned}
\label{eq:ossq_forcing}
\end{equation}
The resulting forced system for each nonzero wavenumber pair can be written as
\begin{equation}
    \begin{pmatrix}
        \Delta & 0
        \\
        0 & \mathcal{I}
    \end{pmatrix}
    \frac{\partial}{\partial t}
    \begin{pmatrix}
        \hat{v}
        \\
        \hat{\eta}
    \end{pmatrix}
    =
    \begin{pmatrix}
        \mathcal{L}_{OS} & 0
        \\
        -\mathrm{i}\beta U' & \mathcal{L}_{SQ}
    \end{pmatrix}
    \begin{pmatrix}
        \hat{v}
        \\
        \hat{\eta}
    \end{pmatrix}
    +
    \begin{pmatrix}
        \hat{g}_{OS}
        \\
        \hat{g}_{SQ}
    \end{pmatrix}.
    \label{eq:generalized_ossq}
\end{equation}

For a wall-normal dependent effective viscosity, the operators are
\begin{equation}
\begin{aligned}
    \mathcal{L}_{OS}
    &=
    -\mathrm{i}\alpha U\Delta
    +
    \mathrm{i}\alpha U''
    +
    \nu_{\mathrm{e}}\Delta^2
    +
    2\nu_{\mathrm{e}}'D\Delta
    +
    \nu_{\mathrm{e}}''
    \left(
        D^2+k^2
    \right),
    \\
    \mathcal{L}_{SQ}
    &=
    -\mathrm{i}\alpha U
    +
    \nu_{\mathrm{e}}\Delta
    +
    \nu_{\mathrm{e}}'D.
\end{aligned}
\label{eq:variable_viscosity_ossq_operators}
\end{equation}

The terms containing $\nu_{\mathrm{e}}'$ and $\nu_{\mathrm{e}}''$ arise from the wall-normal variation of the effective viscosity. When $\nu_{\mathrm{e}}=1/Re$ is constant, equation~\eqref{eq:variable_viscosity_ossq_operators} reduces to the standard molecular viscosity Orr--Sommerfeld/Squire operators.

The no-slip condition at the two walls becomes
\begin{equation}
    \hat{v}
    =
    D\hat{v}
    =
    \hat{\eta}
    =
    0.
    \label{eq:ossq_boundary_conditions}
\end{equation}
Defining the Orr--Sommerfeld/Squire state
\begin{equation}
    \bm{q}
    =
    \begin{bmatrix}
        \hat{v}
        \\
        \hat{\eta}
    \end{bmatrix},
\end{equation}
the continuous dynamics can be expressed as
\begin{equation}
    \frac{\partial\bm{q}}{\partial t}
    =
    \mathcal{A}\bm{q}
    +
    \bm{f},
    \qquad
    \mathcal{A}
    =
    \begin{pmatrix}
        \Delta & 0
        \\
        0 & \mathcal{I}
    \end{pmatrix}^{-1}
    \begin{pmatrix}
        \mathcal{L}_{OS} & 0
        \\
        -\mathrm{i}\beta U' & \mathcal{L}_{SQ}
    \end{pmatrix},
    \label{eq:continuous_ossq_system}
\end{equation}
where the effective forcing in state coordinates is
defined as
\begin{equation}
    \bm{f}
    =
    \begin{bmatrix}
        \Delta^{-1}\hat{g}_{OS}
        \\
        \hat{g}_{SQ}
    \end{bmatrix}.
    \label{eq:ossq_effective_forcing}
\end{equation}

The corresponding Cartesian velocity components in Fourier space are recovered through
\begin{equation}
    \hat{\bm{u}}
    =
    \begin{bmatrix}
        \hat{u}
        \\
        \hat{v}
        \\
        \hat{w}
    \end{bmatrix}
    =
    \mathcal{C}\bm{q},
    \label{eq:continuous_velocity_mapping}
\end{equation}
where
\begin{equation}
    \mathcal{C}
    =
    \begin{pmatrix}
        \mathrm{i}\alpha D/k^2
        &
        -\mathrm{i}\beta/k^2
        \\
        I
        &
        0
        \\
        \mathrm{i}\beta D/k^2
        &
        \mathrm{i}\alpha/k^2
    \end{pmatrix}.
    \label{eq:ossq_output_operator}
\end{equation}

\subsection{Energy weighted controllability modes}

\label{sec:controllability_modes}

The forcing introduced in the preceding subsection provides an input to the Orr--Sommerfeld/Squire dynamics. In an input-output formulation, the nonlinear terms omitted from the mean-flow-linearized equations may be represented as forcing \citep{mckeon2010jfm}. When expressed in Cartesian velocity coordinates, such forcing requires an input  operator to map it onto the Orr--Sommerfeld/Squire state \citep{jovanovic2005jfm}. In the present work, however, the controllability modes are obtained from a prescribed stochastic excitation acting directly on the energy-weighted state, rather than from an explicit model of the Cartesian nonlinear forcing. To introduce this formulation, the kinetic energy inner product is first expressed in velocity and Orr--Sommerfeld/Squire coordinates.

The kinetic energy inner product between two velocity fields is
\begin{equation}
    \left\langle
        \widehat{\bm{u}}_1,
        \widehat{\bm{u}}_2
    \right\rangle_E
    =
    \frac{1}{2}
    \int_{-1}^{1}
        \widehat{\bm{u}}_1^{H}
        \widehat{\bm{u}}_2
    \,\mathrm{d}y.
    \label{eq:velocity_energy_inner_product}
\end{equation}

Since $\widehat{\bm{u}}=\mathcal{C}\bm{q}$, the same inner product can be written in Orr--Sommerfeld/Squire coordinates as
\begin{equation}
    \left\langle
        \bm{q}_1,\bm{q}_2
    \right\rangle_E
    =
    \int_{-1}^{1}
        \bm{q}_1^H
        \mathcal{Q}
        \bm{q}_2
    \,\mathrm{d}y,
    \label{eq:energy_inner_product}
\end{equation}

where
\begin{equation}
    \mathcal{Q}
    =
    \frac{1}{2}
    \mathcal{C}^H
    \mathcal{C}
    \label{eq:ossq_energy_operator}
\end{equation}
is the energy weighting matrix in Orr--Sommerfeld/Squire coordinates.

Introducing the factorization
\begin{equation}
    \mathcal{Q}
    =
    \mathcal{F}^{H}\mathcal{F},
    \label{eq:energy_factorization}
\end{equation}
the energy weighted state is defined as
\begin{equation}
    \widetilde{\bm{q}}
    =
    \mathcal{F}\bm{q},
    \label{eq:energy_weighted_state}
\end{equation}
such that
\begin{equation}
    \|\bm{q}\|_E^2
    =
    \int_{-1}^{1}
        \widetilde{\bm{q}}^{H}
        \widetilde{\bm{q}}
    \,\mathrm{d}y.
    \label{eq:energy_norm}
\end{equation}

Applying the energy-weighting transformation to the forced Orr--Sommerfeld/Squire system yields
\begin{equation}
    \frac{\mathrm{d}\widetilde{\bm{q}}}{\mathrm{d}t}
    =
    \widetilde{\mathcal{A}}
    \widetilde{\bm{q}}
    +
    \widetilde{\bm{f}},
    \qquad
    \widetilde{\mathcal{A}}
    =
    \mathcal{F}
    \mathcal{A}
    \mathcal{F}^{-1},
    \label{eq:general_weighted_forcing}
\end{equation}
where $\widetilde{\bm{f}}=\mathcal{F}\bm{f}$ denotes the forcing in energy-weighted coordinates.

In the present work, $\widetilde{\bm{f}}$ is modelled as a zero-mean, temporally white stochastic input with identity covariance,
\begin{equation}
    \mathbb{E}
    \left[
        \widetilde{\bm{f}}(t)
        \widetilde{\bm{f}}^{H}(t')
    \right]
    =
    \mathcal{I}\delta(t-t').
    \label{eq:energy_white_noise}
\end{equation}
This corresponds to equal excitation intensity in all energy-weighted state directions.

For a stable operator, the corresponding infinite-time controllability Gramian is
\begin{equation}
    \widetilde{\mathcal{W}}_c
    =
    \int_0^\infty
    e^{\widetilde{\mathcal{A}}t}
    e^{\widetilde{\mathcal{A}}^{H}t}
    \,\mathrm{d}t,
    \label{eq:energy_controllability_gramian}
\end{equation}
which satisfies the Lyapunov equation
\begin{equation}
    \widetilde{\mathcal{A}}
    \widetilde{\mathcal{W}}_c
    +
    \widetilde{\mathcal{W}}_c
    \widetilde{\mathcal{A}}^{H}
    +
    \mathcal{I}
    =
    0.
    \label{eq:energy_controllability_lyapunov}
\end{equation}

The prescribed stochastic excitation has identity covariance in energy-weighted coordinates, but not generally in the original Orr--Sommerfeld/Squire coordinates, and is not intended to reproduce the statistics of the nonlinear forcing in the momentum equations.

The controllability Gramian characterizes the stationary covariance of the response to the prescribed stochastic excitation \citep{farrell1993pof,farrell2001jas, dergham2013jfm,herrmann2023jfm}. Its eigendecomposition is
\begin{equation}
    \widetilde{\mathcal{W}}_c
    \widetilde{\bm{\psi}}_j
    =
    \lambda_j
    \widetilde{\bm{\psi}}_j,
    \qquad
    \lambda_1
    \geq
    \lambda_2
    \geq
    \cdots.
    \label{eq:controllability_eigenproblem}
\end{equation}
The eigenvectors $\widetilde{\bm{\psi}}_j$ are the controllability modes in energy weighted coordinates. In this setting, they are equivalent to the empirical orthogonal functions of the stationary response to a stochastic excitation. The eigenvalues $\lambda_{j}$ quantify the variance associated with each mode and are ordered in decreasing magnitude. The corresponding modes in the original Orr--Sommerfeld/Squire coordinates are
\begin{equation}
    \bm{\psi}_j
    =
    \mathcal{F}^{-1}
    \widetilde{\bm{\psi}}_j,
    \label{eq:unweighted_controllability_modes}
\end{equation}
which are orthonormal with respect to the kinetic energy inner product,
\begin{equation}
    \left\langle
        \bm{\psi}_i,
        \bm{\psi}_j
    \right\rangle_E
    =
    \delta_{ij}.
    \label{eq:controllability_orthogonality}
\end{equation}
Finally, the velocity modes used for reconstruction are
\begin{equation}
    \bm{\phi}_j
    =
    \mathcal{C}\bm{\psi}_j
    =
    \mathcal{C}
    \mathcal{F}^{-1}
    \widetilde{\bm{\psi}}_j.
    \label{eq:velocity_controllability_modes}
\end{equation}

\subsection{Data-driven modes}

For comparison, proper orthogonal decomposition (POD) is used as a data-driven reference. POD modes provide an orthonormal basis that minimizes the mean square kinetic energy reconstruction error of the velocity fluctuations for a given basis dimension~\citep{Berkooz1993}. For each wavenumber pair $(\alpha,\beta)$, the leading POD mode can be defined through the optimization problem
\begin{equation}
    \max_{\bm{\phi}}
    \frac{
        \overline{
            \left|
                \left\langle
                    \bm{\phi},
                    \widehat{\bm{u}}^{(\alpha,\beta)}
                \right\rangle_E
            \right|^2
        }
    }{
        \left\langle
            \bm{\phi},
            \bm{\phi}
        \right\rangle_E
    },
    \label{eq:pod_optimization}
\end{equation}
where $\overline{(\cdot)}$ denotes the ensemble average.

The corresponding POD modes satisfy the eigenvalue problem
\begin{equation}
    \frac{1}{2}
    \int_{-1}^{1}
    \overline{
        \widehat{\bm{u}}^{(\alpha,\beta)}(y,t)
        \widehat{\bm{u}}^{(\alpha,\beta)H}(y',t)
    }
    \bm{\phi}_j^{\mathrm{POD}}(y')
    \,\mathrm{d}y'
    =
    \lambda_j^{\mathrm{POD}}
    \bm{\phi}_j^{\mathrm{POD}}(y),
    \label{eq:pod_eigenproblem}
\end{equation}
where $\lambda_j^{\mathrm{POD}}$ quantifies the mean kinetic energy associated with the $j$th mode. The modes are ordered by decreasing eigenvalue and are orthonormal under the same kinetic energy inner product used for the controllability modes.

\section{Numerical methodology}
\label{sec:methodology}

This section describes the numerical data and the procedures used to evaluate the modal bases introduced in \S\ref{sec:mathematical_model}. We first summarize the DNS databases, the discretization of the mean-flow-linearized operators, and the spectral domain retained for the analysis. We then describe the construction of the molecular and eddy viscosity-based modal families, the two strategies used to select modes across wavenumber space, and the statistical quantities and performance metrics employed to assess their reconstruction of the DNS fields.

\subsection{DNS databases and spectral discretization}
\label{sec:dns_and_discretization}

The reference velocity fields are obtained from direct numerical simulations performed using the spectral code \emph{Channelflow} \citep{gibson2008jfm,gibson2014chflow}. The computational domain has dimensions $4\pi \times 2 \times 2\pi$ for the $\Rey_\tau \approx 180$ case and $2\pi \times 2 \times \pi$ for the $\Rey_\tau \approx 550$ and $1000$ cases, corresponding to directions $x,y,z$ respectively. Periodic boundary conditions are assumed in the streamwise and spanwise directions and no-slip boundary conditions at the channel walls. The wall-normal direction ($y$) was discretized with Chebyshev polynomials, following the resolution used in previous studies~\citep{lozano2014effect}, and the streamwise ($x$) and spanwise ($z$) directions were discretized using Fourier modes, including dealiasing~\citep{delAlamo2004scaling}. The resulting DNS was validated~\citep{martini2020jfm} through comparison with established channel flow simulations~\citep{delAlamo2003spectra} and was subsequently employed in further studies of turbulent channel flow~\citep{abreu2020ijhff, amaral2021jfm, amaral2024aps}. The simulations were initialized from turbulent velocity fields and advanced until the initial numerical transients had decayed and statistical stationarity was established. This was verified by monitoring the convergence of global flow quantities, including total kinetic energy and wall shear stress. The numerical parameters and temporal sampling used for the present analysis are summarized in Table~\ref{tab:dns_parameters}.

\begin{table}
\begin{center}
\def~{\hphantom{0}}
\begin{tabular}{lccclllclllll}
$\Rey_{\tau}$
& $\Rey$
& $N_x$
& $N_y$
& $N_z$
& $\Delta x^+$
& $\Delta z^+$
& $\Delta y_{\min}^+$
& $\Delta y_{\max}^+$
& $N_t$
& $\Delta t^+$
\\[3pt]
180 (179)
& 2800
& 192
& 129
& 192
& 11.71
& 5.86
& $5.39\times10^{-2}$
& 4.39
& 3601
& 5.72
\\
550 (543)
& 10000
& 384
& 257
& 384
& 8.89
& 4.44
& $4.09\times10^{-2}$
& 6.66
& 3000
& 2.95
\\
1000 (996)
& 20000
& 484
& 385
& 484
& 12.93
& 6.47
& $3.33\times10^{-2}$
& 8.15
& 1747 
& 7.44
\end{tabular}
\caption{Channel flow DNS parameters for the cases considered.}
\label{tab:dns_parameters}
\end{center}
\end{table}

The nominal friction Reynolds-number is reported first, with the value measured from the DNS shown in parentheses. Here, $N_x$, $N_y$, and $N_z$ denote the numbers of grid points in the streamwise, wall-normal, and spanwise directions, respectively. The wall-parallel grid spacings $\Delta x^+$ and $\Delta z^+$ are uniform, whereas $\Delta y_{\min}^+$ and $\Delta y_{\max}^+$ denote the minimum and maximum wall-normal spacings of the Chebyshev grid. The superscript $+$ indicates normalization in viscous units using the friction velocity $u_\tau$ and the viscous length $\ell_\nu=\nu/u_\tau$.

The temporal quantities reported in Table~\ref{tab:dns_parameters} correspond to the time series used throughout the present analysis. The records contain $N_t$ snapshots separated by $\Delta t^+$.

The $\Rey_\tau\approx180$ and $\Rey_\tau\approx550$ cases are as described in Table~\ref{tab:dns_parameters}, with 3601 snapshots sampled at $\Delta t=0.5$, corresponding to $\Delta t^+ = 5.72$ for the $\Rey_\tau\approx180$ case, and 3000 snapshots sampled at $\Delta t=0.1$, with $\Delta t^+ = 2.95$, for the $\Rey_\tau\approx550$ case.
For the $\Rey_\tau\approx1000$ case, the original DNS database contains $5241$ snapshots sampled at $\Delta t=0.05$, corresponding to $\Delta t^+=2.48$. Every third snapshot was retained for the analyses reported here, resulting in a time series of $1747$ snapshots with an effective sampling interval $\Delta t=0.15$, or $\Delta t^+=7.44$.

The turbulent mean velocity profile $U(y)$ used in the linear operators is computed by time and space averaging these statistically stationary DNS time series over the homogeneous directions $x$ and $z$. 

For each case, the Orr--Sommerfeld/Squire operators are discretized in $y$ using Chebyshev differentiation matrices. The wall-normal quadrature matrix $\bm{W}$ and the discrete velocity mapping $\bm{C}$ are constructed consistently with the same discretization. Defining
\begin{equation}
    \bm{W}_u
    =
    \frac{1}{2}
    \operatorname{diag}
    \left(
        \bm{W},
        \bm{W},
        \bm{W}
    \right),
    \label{eq:discrete_velocity_energy_weight}
\end{equation}
the discrete kinetic energy matrix in Orr--Sommerfeld/Squire coordinates is
\begin{equation}
    \bm{Q}
    =
    \bm{C}^{H}
    \bm{W}_u
    \bm{C}.
    \label{eq:discrete_ossq_energy_matrix}
\end{equation}
The boundary conditions in equation~\eqref{eq:ossq_boundary_conditions} are imposed before solving the Lyapunov equation.

The velocity snapshots are Fourier transformed in $x$ and $z$. Only the wavenumber pairs within the cutoff values listed in Table~\ref{tab:wavenumber_cutoffs} are retained. This filtering places the DNS snapshots and equation-based modes on the same spectral support and reduces the cost of computing the Gramians and modal projections. The retained spectral domains differ between Reynolds-number cases, with the maximum wavenumbers in viscous units decreasing as $\Rey_\tau$ increases. Consequently, the reconstruction analysis is restricted to different ranges of spatial scales at each Reynolds number, and the reported energy losses are evaluated relative to the corresponding filtered DNS fields.

\begin{table}
\begin{center}
\def~{\hphantom{0}}
\begin{tabular}{lcclllll}
$\Rey_{\tau}$
& $N_\alpha$
& $N_\beta$
& $\alpha_{\mathrm{cut}}$
& $\beta_{\mathrm{cut}}$
& $\alpha_{\mathrm{cut}}^+$
& $\beta_{\mathrm{cut}}^+$
& Downsampling ratio
\\[3pt]
180 (179)
& 15
& 32
& 8
& 31
& 0.0447
& 0.1732
& 77
\\
550 (543)
& 31
& 32
& 16
& 62
& 0.0295
& 0.1142
& 148
\\
1000 (996)
& 31
& 40
& 15
& 78
& 0.0151
& 0.0783
& 188
\end{tabular}
\caption{Wavenumber cutoff values used to filter the DNS databases.}
\label{tab:wavenumber_cutoffs}
\end{center}
\end{table}

The quantities $N_\alpha$ and $N_\beta$ denote the numbers of retained streamwise and spanwise wavenumbers, respectively. The corresponding set of wavenumber pairs retained in the discrete spectral representation is denoted by $\mathcal{K}$, with
\begin{equation}
    N_{\alpha\beta}
    =
    N_\alpha N_\beta
    \label{eq:number_wavenumber_pairs}
\end{equation}
the total number of retained wavenumber pairs. The quantities $\alpha_{\mathrm{cut}}$ and $\beta_{\mathrm{cut}}$ denote the upper cutoff values used to define the retained spectral domain. Since lengths are nondimensionalized by the channel half-height, the inner-scaled wavenumbers are
\begin{equation}
    \alpha^+
    =
    \frac{\alpha}{\Rey_\tau},
    \qquad
    \beta^+
    =
    \frac{\beta}{\Rey_\tau}.
    \label{eq:inner_wavenumbers}
\end{equation}
The corresponding wavelengths in viscous units are
\begin{equation}
    \lambda_x^+
    =
    \frac{2\pi}{|\alpha^+|},
    \qquad
    \lambda_z^+
    =
    \frac{2\pi}{|\beta^+|}.
    \label{eq:inner_wavelengths}
\end{equation}
The downsampling ratio in Table~\ref{tab:wavenumber_cutoffs} quantifies the reduction in the number of retained Fourier coefficients relative to the original DNS grid. Wavenumbers with $\alpha=0$ or $\beta=0$ are omitted from logarithmic wavelength representations because the corresponding wavelength is unbounded.

\subsection{Construction and selection of the modal bases}
\label{sec:basis_construction}

For each retained wavenumber pair with $k^2>0$, two Orr--Sommerfeld/Squire operators are constructed as described above. The zero wavenumber component is treated separately using the reduced formulation described below. The first operator contains only the molecular viscosity,
\begin{equation}
    \nu_{\mathrm{e}}
    =
    \frac{1}{\Rey},
\end{equation}
whereas the second uses the Cess profile in equation~\eqref{eq:cess_profile}. 

After discretization in the wall-normal direction, equations \eqref{eq:continuous_ossq_system} and \eqref{eq:continuous_velocity_mapping} yield
\begin{equation}
    \frac{\mathrm{d}\bm{q}}{\mathrm{d}t}
    =
    \bm{A}\bm{q}
    +
    \bm{f},
    \qquad
    \hat{\bm{u}}
    =
    \bm{C}\bm{q}.
    \label{eq:discrete_ossq_system}
\end{equation}

The zero wavenumber pair requires a separate treatment because the velocity mapping in equation~\eqref{eq:ossq_output_operator} contains $k^{-2}$ and is therefore undefined for $(\alpha,\beta)=(0,0)$. For this spatially homogeneous Fourier component, incompressibility and the wall boundary conditions imply $\widehat{v}=0$, leaving the reduced state
\begin{equation}
    \bm{q}_{00}
    =
    \begin{bmatrix}
        \widehat{u}\\
        \widehat{w}
    \end{bmatrix}.
\end{equation}
The corresponding discrete dynamics are
\begin{equation}
    \frac{\mathrm{d}\bm{q}_{00}}{\mathrm{d}t}
    =
    \bm{A}_{00}\bm{q}_{00}
    +
    \bm{f}_{00},
    \qquad
    \bm{A}_{00}
    =
    \begin{bmatrix}
        \operatorname{diag}(\nu_{\mathrm e})\bm{D}_2
        +
        \operatorname{diag}(\nu_{\mathrm e}')\bm{D}_1
        &
        \bm{0}
        \\
        \bm{0}
        &
        \operatorname{diag}(\nu_{\mathrm e})\bm{D}_2
        +
        \operatorname{diag}(\nu_{\mathrm e}')\bm{D}_1
    \end{bmatrix},
    \label{eq:zero_wavenumber_dynamics}
\end{equation}
where $\bm{D}_{1}$ and $\bm{D}_{2}$ are the first and second order Chebyshev differentiation matrices, and $\nu_e$ and $\nu_e' = {d\nu_e}/{dy}$ are evaluated at the wall-normal collocation points. The reduced state is mapped to the Cartesian velocity components through 
\begin{equation}
    \bm{C}_{00}
    =
    \begin{bmatrix}
        \bm{I} & \bm{0}\\
        \bm{0} & \bm{0}\\
        \bm{0} & \bm{I}
    \end{bmatrix}.
    \label{eq:zero_wavenumber_mapping}
\end{equation}
Using the discrete velocity energy weight in equation~\eqref{eq:discrete_velocity_energy_weight}, the corresponding energy matrix is
\begin{equation}
    \bm{Q}_{00}
    =
    \frac{1}{2}
    \begin{bmatrix}
        \bm{W} & \bm{0}\\
        \bm{0} & \bm{W}
    \end{bmatrix}
    =
    \bm{C}_{00}^{T}
    \bm{W}_u
    \bm{C}_{00}.
    \label{eq:zero_wavenumber_energy}
\end{equation}
This reduced formulation is used for the zero wavenumber component, while the standard Orr--Sommerfeld/Squire representation is used for all $k^2=\alpha^2+\beta^2>0$. 

For both formulations, the discrete kinetic energy matrix is factorized as
\begin{equation}
    \bm{Q}
    =
    \bm{F}^{H}\bm{F},
    \qquad
    \widetilde{\bm{q}}
    =
    \bm{F}\bm{q},
    \qquad
    \widetilde{\bm{A}}
    =
    \bm{F}\bm{A}\bm{F}^{-1}.
    \label{eq:discrete_energy_transformation}
\end{equation}
The corresponding forcing in energy-weighted coordinates is $\widetilde{\bm{f}}=\bm{F}\bm{f}$, and the full-state stochastic excitation follows the identity covariance  assumption introduced in equation~\eqref{eq:energy_white_noise}. The corresponding controllability Gramians are then obtained by solving the discrete counterpart of equation~\eqref{eq:energy_controllability_lyapunov} using the energy-weighted operators $\widetilde{\bm{A}}$. Their eigenvectors are mapped to Cartesian velocity coordinates using equation~\eqref{eq:velocity_controllability_modes}.

For each retained wavenumber pair, POD modes are also computed directly from the corresponding filtered DNS Fourier coefficients using the kinetic energy inner product defined in \S\ref{sec:reconstruction_metrics}.

Two strategies are considered for assembling a truncated basis over the retained wavenumber domain. In the first, a fixed number $n_m$ of modes is retained for every wavenumber pair. If $N_{\alpha\beta}=N_\alpha N_\beta$ is the number of retained pairs, the resulting basis contains
\begin{equation}
    N_m
    =
    n_mN_{\alpha\beta}
    \label{eq:uniform_basis_size}
\end{equation}
modes. This strategy distributes the basis uniformly across the retained wavenumber domain, independently of the relative magnitude of the modal eigenvalues.

In the second strategy, the modal eigenvalues from all retained wavenumber pairs are pooled and ranked in descending order. The first $N_m$ modes in this global ordering are retained. The ranking is performed independently for each modal family, using the controllability Gramian eigenvalues for both controllability bases and the energy eigenvalues obtained from the DNS snapshot covariance for POD. Consequently, wavenumber pairs associated with large eigenvalues may contribute several modes, whereas other pairs may contribute few or none. The same total basis size $N_m$ is used for the uniform and globally ranked selections.

For a given modal family and total basis size $N_m$, let $\mathcal{I}_{\alpha\beta}(N_m)$ denote the set of local modal indices retained at the wavenumber pair ($\alpha,\beta$).

For the globally ranked controllability bases, let $s \in \{\mathrm{mol},\mathrm{Cess}\}$ denote the molecular viscosity and Cess-based bases, respectively. The number of modes retained at each wavenumber pair is then 
\begin{equation}
    M^{(s)}(\alpha,\beta;N_m)
    =
    \left|
        \mathcal{I}_{\alpha\beta}^{(s)}(N_m)
    \right|.
    \label{eq:selected_mode_distribution}
\end{equation}

By construction, 
\begin{equation}
    \sum_{(\alpha,\beta)\in\mathcal{K}}
    M^{(s)}(\alpha,\beta;N_m)
    =
    N_m.
    \label{eq:selected_mode_count}
\end{equation}
Thus, $M^{(s)}$ describes how the total number of globally selected controllability modes is distributed over the retained wavenumber domain.

For the uniform allocation, POD provides the optimal reconstruction within each wavenumber subspace in the mean square kinetic energy sense for a given number of modes per pair. For the globally ranked selection, the POD eigenvalues from all retained wavenumber pairs are pooled and ranked in the same manner, yielding the corresponding data-driven allocation of a given basis dimension over the retained wavenumber domain.

To compare the two strategies using a common measure of basis size, the horizontal coordinate is reported as the average number of modes per wavenumber pair,
\begin{equation}
    \overline{n}_m
    =
    \frac{N_m}{N_{\alpha\beta}}.
    \label{eq:average_modes_per_pair}
\end{equation}

\subsection{Projection and reconstruction diagnostics}
\label{sec:reconstruction_metrics}

The reconstruction diagnostics are evaluated from DNS velocity fluctuations projected onto the retained modal subspaces. The projection is performed independently at each retained wavenumber pair using the Cartesian velocity coefficients. For each retained wavenumber pair $(\alpha,\beta)$ and time instant $t$, the wall-normal profiles of the Fourier transformed DNS velocity components are assembled into the discrete vector
\begin{equation}
    \widehat{\bm{u}}_{\mathrm{DNS}}^{(\alpha,\beta)}(t)
    =
    \begin{bmatrix}
        \widehat{u}_{\mathrm{DNS}}^{(\alpha,\beta)}(t)
        \\
        \widehat{v}_{\mathrm{DNS}}^{(\alpha,\beta)}(t)
        \\
        \widehat{w}_{\mathrm{DNS}}^{(\alpha,\beta)}(t)
    \end{bmatrix},
    \label{eq:dns_velocity_state}
\end{equation}
where each block contains the values of the corresponding velocity component at the retained wall-normal discretization points. All reconstructed quantities correspond to velocity fluctuations. The turbulent mean profile is therefore subtracted from the streamwise component of the zero wavenumber coefficient before projection.

As shown in \S\ref{sec:controllability_modes}, the controllability modes mapped to Cartesian velocity coordinates are orthonormal under the kinetic energy inner product,
\begin{equation}
    \left(
        \bm{\phi}_i^{(\alpha,\beta)}
    \right)^H
    \bm{W}_u
    \bm{\phi}_j^{(\alpha,\beta)}
    =
    \delta_{ij}.
    \label{eq:velocity_mode_orthogonality}
\end{equation}
The DNS velocity coefficients can therefore be projected directly onto the truncated modal subspace associated with each retained wavenumber pair. 

For a given total basis $N_m$, the local basis at $(\alpha,\beta)$ is assembled from the retained index set $\mathcal{I}_{\alpha\beta}(N_m)$ defined in \S\ref{sec:basis_construction},
\begin{equation}
    \bm{\Phi}_{N_m}^{(\alpha,\beta)}
    =
    \begin{bmatrix}
        \bm{\phi}_{j_1}^{(\alpha,\beta)}
        &
        \cdots
        &
        \bm{\phi}_{j_r}^{(\alpha,\beta)}
    \end{bmatrix},
    \qquad
    \{j_1,\ldots,j_r\}
    =
    \mathcal{I}_{\alpha\beta}(N_m),
    \label{eq:retained_basis_matrix}
\end{equation}
where the number of columns $r$ depends on the selection strategy and, for the globally ranked basis, may vary between wavenumber pairs.

The corresponding modal coefficients are
\begin{equation}
    \bm{a}^{(\alpha,\beta)}(t)
    =
    \left(
        \bm{\Phi}_{N_m}^{(\alpha,\beta)}
    \right)^H
    \bm{W}_u
    \widehat{\bm{u}}_{\mathrm{DNS}}^{(\alpha,\beta)}(t),
    \label{eq:modal_coefficients_matrix}
\end{equation}
and the reconstructed Fourier coefficients are
\begin{equation}
    \widehat{\bm{u}}_{N_m}^{(\alpha,\beta)}(t)
    =
    \bm{\Phi}_{N_m}^{(\alpha,\beta)}
    \bm{a}^{(\alpha,\beta)}(t).
    \label{eq:modal_velocity_reconstruction}
\end{equation}

The reconstructed coefficients are compared with the DNS using complementary diagnostics that quantify the overall reconstruction error and the recovery of the energetic organization of the flow in wavenumber and wave speed space.

The overall reconstruction performance is first quantified through the normalized kinetic energy error. For each snapshot, 
\begin{equation}
    \epsilon_E(t_n;N_m)
    =
    \frac{
        \displaystyle
        \sum_{(\alpha,\beta)\in\mathcal{K}}
        \left\|
            \widehat{\bm{u}}_{\mathrm{DNS}}^{(\alpha,\beta)}(t_n)
            -
            \widehat{\bm{u}}_{N_m}^{(\alpha,\beta)}(t_n)
        \right\|_{\bm{W}_u}^{2}
    }{
        \displaystyle
        \sum_{(\alpha,\beta)\in\mathcal{K}}
        \left\|
            \widehat{\bm{u}}_{\mathrm{DNS}}^{(\alpha,\beta)}(t_n)
        \right\|_{\bm{W}_u}^{2}
    },
    \label{eq:snapshot_energy_loss}
\end{equation}
where
\begin{equation}
    \|\bm{u}\|_{\bm{W}_u}^{2}
    =
    \bm{u}^{H}\bm{W}_u\bm{u}.
\end{equation}
The energy loss metric reported throughout the paper is the temporal average of the snapshot-wise normalized errors,
\begin{equation}
    \mathcal{L}_E(N_m)
    =
    \frac{1}{N_t}
    \sum_{n=1}^{N_t}
    \epsilon_E(t_n;N_m).
    \label{eq:normalized_energy_loss}
\end{equation}
Thus, $\mathcal{L}_E=0$ corresponds to exact reconstruction of the spectral DNS representation used in the analysis, whereas $\mathcal{L}_E=1$ corresponds to a reconstruction error whose kinetic energy equals that of the reference field. The mean fraction of DNS fluctuation energy captured by the modal projection is therefore $R_E(N_m)=1-\mathcal{L}_E(N_m)$. This quantity is evaluated over the retained  spectral domain and follows the same snapshot-wise averaging used to define $\mathcal{L}_E$.

POD minimizes the ensemble-averaged squared kinetic energy reconstruction error, whereas the metric $\mathcal{L}_E$ averages the relative errors of individual snapshots. These two criteria coincide when the total DNS fluctuation energy is constant across snapshots and become approximately equivalent when its temporal variations are small. Accordingly, POD is used as the optimal data-driven benchmark in the mean square kinetic energy sense and as a practical lower-bound reference for the reconstruction losses considered here.

The Fourier representation used in the reconstruction stores only the non-negative spanwise wavenumbers, $\beta\geq0$, exploiting the conjugate symmetry of the Fourier coefficients of the real velocity field. The energy loss metric is evaluated consistently over this stored spectral representation for both the DNS and reconstructed fields.

While $\mathcal{L}_E$ provides a global measure of reconstruction accuracy, it does not indicate how the reconstructed energy is distributed across spatial scales. This distribution is therefore examined through the energy spectral density. 
\label{sec:wavenumber_spectra}

Because the flow is homogeneous in the streamwise and spanwise directions, the velocity fluctuations are represented as
\begin{equation}
    \bm{u}(x,y,z,t)
    =
    \sum_{(\alpha,\beta)\in\mathcal{K}}
    \widehat{\bm{u}}(\alpha,y,\beta,t)
    \exp
    \left[
        \mathrm{i}(\alpha x+\beta z)
    \right].
    \label{eq:velocity_fourier_expansion}
\end{equation}
At a fixed wall-normal position, the Fourier coefficient is the three component vector
\begin{equation}
    \widehat{\bm{u}}(\alpha,y,\beta,t)
    =
    \begin{bmatrix}
        \widehat{u}(\alpha,y,\beta,t)
        \\
        \widehat{v}(\alpha,y,\beta,t)
        \\
        \widehat{w}(\alpha,y,\beta,t)
    \end{bmatrix}.
\end{equation}
This pointwise vector should be distinguished from the discrete vector in equation~\eqref{eq:dns_velocity_state}, which contains the complete wall-normal profiles.

The energy spectral densities are obtained directly from the temporal ensemble of spatial Fourier coefficients; no temporal Fourier transform is used for this diagnostic. The Fourier coefficients are first expressed in friction velocity units,
\begin{equation}
    \widehat{u}_i^+
    =
    \frac{\widehat{u}_i}{u_\tau},
    \qquad
    i\in\{u,v,w\},
\end{equation}
and the time averaged component spectra are defined as
\begin{equation}
    E_{ii}(\alpha,y,\beta)
    =
    \frac{1}{N_t}
    \sum_{n=1}^{N_t}
    \left|
        \widehat{u}_i^+(\alpha,y,\beta,t_n)
    \right|^2,
    \qquad
    i\in\{u,v,w\}.
    \label{eq:wavenumber_spectrum}
\end{equation}
The DNS representation stores the non-negative spanwise wavenumbers, and the corresponding negative $\beta$ coefficients are reconstructed from conjugate symmetry before the spectral energy is accumulated.

The turbulent kinetic energy spectrum is
\begin{equation}
    E_k(\alpha,y,\beta)
    =
    \frac{1}{2}
    \left(
        E_{uu}
        +
        E_{vv}
        +
        E_{ww}
    \right).
    \label{eq:tke_spectrum}
\end{equation}

For logarithmic representations of the wavenumber or wavelength domain, the premultiplied component spectra are defined as
\begin{equation}
    \Phi_{ii}(\alpha,y,\beta)
    =
    |\alpha\beta|
    E_{ii}(\alpha,y,\beta),
    \qquad
    i\in\{u,v,w\},
    \label{eq:premultiplied_component_spectra}
\end{equation}
with
\begin{equation}
    \Phi_k
    =
    \frac{1}{2}
    \left(
        \Phi_{uu}
        +
        \Phi_{vv}
        +
        \Phi_{ww}
    \right).
    \label{eq:premultiplied_spectra}
\end{equation}
The factor $|\alpha\beta|$ expresses the spectral contribution per logarithmic interval of streamwise and spanwise wavenumber.

The spectral maps are represented over one quadrant of the $(\alpha,\beta)$ plane. For the wall-normal-integrated quantities, the equivalent contribution of the four symmetry related quadrants is included through a factor of four. Accordingly,
\begin{equation}
    E_{ii}^{\mathrm{int}}(\alpha,\beta)
    =
    4
    \int_{-1}^{1}
    E_{ii}(\alpha,y,\beta)
    \,\mathrm{d}y,
    \label{eq:wall_normal_integrated_spectrum}
\end{equation}
and
\begin{equation}
    E_k^{\mathrm{int}}
    =
    \frac{1}{2}
    \left(
        E_{uu}^{\mathrm{int}}
        +
        E_{vv}^{\mathrm{int}}
        +
        E_{ww}^{\mathrm{int}}
    \right).
    \label{eq:wall_normal_integrated_tke}
\end{equation}
The corresponding wall-normal-integrated premultiplied spectra are
\begin{equation}
    \Phi_{ii}^{\mathrm{int}}(\alpha,\beta)
    =
    |\alpha\beta|
    E_{ii}^{\mathrm{int}}(\alpha,\beta),
    \label{eq:wall_normal_integrated_premultiplied_spectrum}
\end{equation}
and
\begin{equation}
    \Phi_k^{\mathrm{int}}
    =
    \frac{1}{2}
    \left(
        \Phi_{uu}^{\mathrm{int}}
        +
        \Phi_{vv}^{\mathrm{int}}
        +
        \Phi_{ww}^{\mathrm{int}}
    \right).
    \label{eq:wall_normal_integrated_premultiplied_tke}
\end{equation}
All wall-normal integrations are evaluated using the same quadrature rule employed in the kinetic energy inner product.

The wall-normal-integrated spectra also provide a reference for interpreting
the global modal allocation introduced in \S\ref{sec:basis_construction}. The mode count distribution $M^{(s)}$ is represented in both wavelength coordinates, $(\lambda_x^+,\lambda_z^+)$, and wavenumber coordinates, $(\alpha^+,\beta^+)$. In wavelength coordinates, $M^{(s)}$ is compared with contours of the premultiplied DNS TKE spectrum $\Phi_k^{\mathrm{int}}$, whereas in wavenumber coordinates it is compared with the non-premultiplied spectrum $E_k^{\mathrm{int}}$. These two representations provide complementary views of how the globally selected controllability modes are distributed relative to the energetic organization of the DNS.

The distance from the nearest wall is expressed in viscous units as
\begin{equation}
    y^+
    =
    \Rey_\tau
    \left(
        1-|y|
    \right).
    \label{eq:wall_distance_plus}
\end{equation}
For the detailed analysis at $\Rey_\tau\approx550$, spectra are evaluated at the grid points closest to the nominal positions $y^+\approx15$, $100$, and $200$. The DNS and reconstructed fields are processed using the same temporal ensemble, quadrature rule, and retained wavenumber support. Common contour levels based on the DNS reference are used for the wavenumber spectrum comparisons, so differences in contour extent represent differences in both spectral localization and amplitude.

To quantify the agreement between the reconstructed and DNS energy spectral densities, a normalized integrated spectral error is defined for each velocity component as
\begin{equation}
    \mathcal{E}_{ii}^{\mathrm{int}}(N_m)
    =
    \frac{
        \displaystyle
        \sum_{(\alpha,\beta)\in\mathcal{K}_{++}}
        \left|
            E_{ii,N_m}^{\mathrm{int}}(\alpha,\beta)
            -
            E_{ii,\mathrm{DNS}}^{\mathrm{int}}(\alpha,\beta)
        \right|
    }{
        \displaystyle
        \sum_{(\alpha,\beta)\in\mathcal{K}_{++}}
        E_{ii,\mathrm{DNS}}^{\mathrm{int}}(\alpha,\beta)
    },
    \label{eq:integrated_spectral_error}
\end{equation}
where $i\in\{u,v,w\}$ and $\mathcal{K}_{++}$ denotes the retained wavenumber pairs with $\alpha>0$ and $\beta>0$. The absolute differences are summed before normalization to avoid cancellation between overestimated and underestimated spectral regions. Although the spectral maps display premultiplied energy spectral densities, the errors are evaluated using the corresponding non-premultiplied quantities. The same definition is used at individual wall-normal locations, replacing $E_{ii}^{\mathrm{int}}$ by $E_{ii}(\alpha,y,\beta)$.

The energy spectral densities characterize the spatial distribution of the reconstructed energy but do not describe its temporal organization. To examine the convective behaviour of the reconstructed structures, selected wavenumber pairs are therefore analysed through the streamwise velocity power spectral density in the $(y^+,c^+)$ plane. Unlike the energy spectral densities, this diagnostic requires a temporal Fourier decomposition at fixed $(\alpha,\beta)$.

Since lengths and velocities are nondimensionalized by $h$ and $U_{\mathrm{bulk}}$, respectively, the phase speed is
\begin{equation}
    c
    =
    \frac{\omega}{\alpha}.
\end{equation}
Its inner-scaled counterpart is
\begin{equation}
    c^+
    =
    \frac{U_{\mathrm{bulk}}}{u_\tau}c
    =
    \frac{\Rey}{\Rey_\tau}
    \frac{\omega}{\alpha}.
    \label{eq:phase_speed}
\end{equation}

The temporal spectra are estimated using Welch method, with blocks of $N_{\mathrm{fft}}=128$ samples for $\Rey_\tau\approx180$ and $N_{\mathrm{fft}}=256$ samples for $\Rey_\tau\approx550$ and $1000$. Consecutive blocks overlap by $75\%$, corresponding to a displacement of $N_{\mathrm{fft}}/4$ samples. Each block is multiplied by the periodic Hann window
\begin{equation}
    w_n
    =
    \sin^2
    \left[
        \frac{\pi(n-1)}{N_{\mathrm{fft}}}
    \right],
    \qquad
    n=1,\ldots,N_{\mathrm{fft}},
    \label{eq:wave_speed_window}
\end{equation}
before the discrete temporal Fourier transform is  computed. The number of complete blocks is 
\begin{equation}
    N_b
    =
    1+
    \left\lfloor
        \frac{N_t-N_{\mathrm{fft}}}
        {N_{\mathrm{fft}}/4}
    \right\rfloor,
    \label{eq:number_wave_speed_blocks}
\end{equation}
where $N_t$ is the number of available temporal samples.

Let
\begin{equation}
    \check{u}^{(b)}
    (y,f_m\mid\alpha,\beta)
\end{equation}
denote the temporal Fourier coefficient of the streamwise velocity in block $b$. A block-averaged spectral quantity is formed as
\begin{equation}
    S_{uu}
    (y,f_m\mid\alpha,\beta)
    \propto
    \frac{1}{N_b}
    \sum_{b=1}^{N_b}
    \left|
        \check{u}^{(b)}
        (y,f_m\mid\alpha,\beta)
    \right|^2.
    \label{eq:wave_speed_temporal_spectrum}
\end{equation}
The same spectral normalization convention is applied to the DNS and reconstructed fields. Since the resulting wave-speed spectral densities are subsequently normalized independently by their respective maxima over the lower half-channel, a common multiplicative factor does not affect the normalized contour levels or their spatial distribution.

The discrete temporal frequencies are separated by
\begin{equation}
    \Delta f
    =
    \frac{1}{N_{\mathrm{fft}}\Delta t},
    \qquad
    \omega_m
    =
    2\pi f_m,
\end{equation}
and each frequency is mapped to the corresponding inner-scaled phase speed,
\begin{equation}
    c_m^+
    =
    \frac{\Rey}{\Rey_\tau}
    \frac{\omega_m}{\alpha}.
    \label{eq:discrete_phase_speed}
\end{equation}

The temporal power spectral density is then expressed in terms of the phase speed through the change of variables $f \mapsto c^+$. The corresponding wave-speed spectral density is given by
\begin{equation}
    S_{uu}^{c}
    \left(
        y^+,c_m^+
        \mid \alpha,\beta
    \right)
    =
    S_{uu}
    \left(
        y,f_m
        \mid \alpha,\beta
    \right)
    \left|
    \frac{\mathrm{d}f}{\mathrm{d}c^+}
    \right|.
    \label{eq:wave_speed_spectrum}
\end{equation}
The resulting distribution is evaluated directly at the discrete phase speeds associated with the temporal Fourier frequencies, without additional binning or smoothing.

For the contour comparisons, the DNS and reconstructed wave-speed spectral densities are normalized independently by their respective maxima over the lower half-channel. Contours corresponding to 25\%, 50\%, and 75\% of the normalized DNS peak are superimposed on the reconstructed distributions to compare the location, shape, and wall-normal extent of the dominant spectral regions.

The turbulent mean velocity is shown in inner units. The relation
\begin{equation}
    U^+(y_c^+)
    =
    c^+
    \label{eq:critical_layer_relation}
\end{equation}
defines the critical layer location $y_c^+$ and provides a reference for interpreting how the reconstructed energy is distributed with respect to wall-normal position and wave speed.

Two representative wavelength pairs are considered. The first, $\lambda_x^+\approx1000$ and $\lambda_z^+\approx100$, represents an energetic near-wall scale, whereas the second,
$\lambda_x^+\approx3410$ and $\lambda_z^+\approx850$, represents a larger-scale energetic structure. The pairs are selected from energetic regions of the premultiplied DNS wavenumber spectrum and are subsequently used to compare the wave speed distributions reconstructed by the two modal families.

\section{Results and discussion}

The ability of the controllability bases to represent turbulent flow statistics is assessed through the projection of DNS velocity fluctuations onto the corresponding modal subspaces. We first assess their overall ability to retain the kinetic energy of the DNS fields and the effect of the mode selection strategy. We then examine how the reconstructed energy is distributed across spatial scales and wall-normal locations, how the global eigenvalue ranking allocates modes throughout wavenumber space, and how the projected fluctuations retain the wave speed distribution observed in the DNS. Together, these diagnostics allow the effect of the Cess eddy viscosity profile to be assessed not only in terms of global reconstruction accuracy, but also in terms of the flow structures preferentially represented by the resulting modal bases.

\subsection{Global reconstruction performance of the modal bases}
\label{sec:results_energy_loss}
\begin{figure}[htb!]
    \centering
    \includegraphics[width=0.95\textwidth]{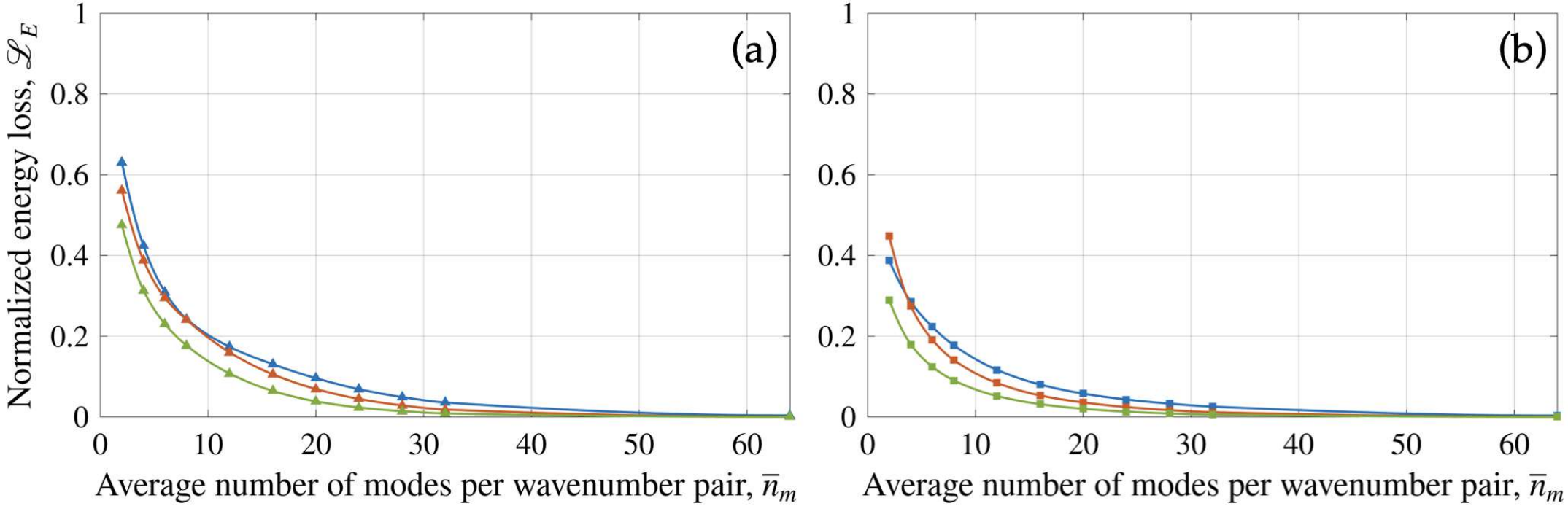}
    \caption{
    Normalized energy loss at $\Rey_{\tau}\approx180$. Blue curves correspond to controllability modes without eddy viscosity, while red curves include the eddy viscosity profile (Cess model). Green curves correspond to POD projections and provide the observed lower-bound reference. (a) corresponds to fixed number of modes assigned to each $(\alpha,\beta)$ pair. In (b), the modes are selected according to an eigenvalue ranking.
    }
    \label{fig:ret180_loss}
\end{figure}

\begin{figure}[htb!]
    \centering
    \includegraphics[width=0.95\textwidth]{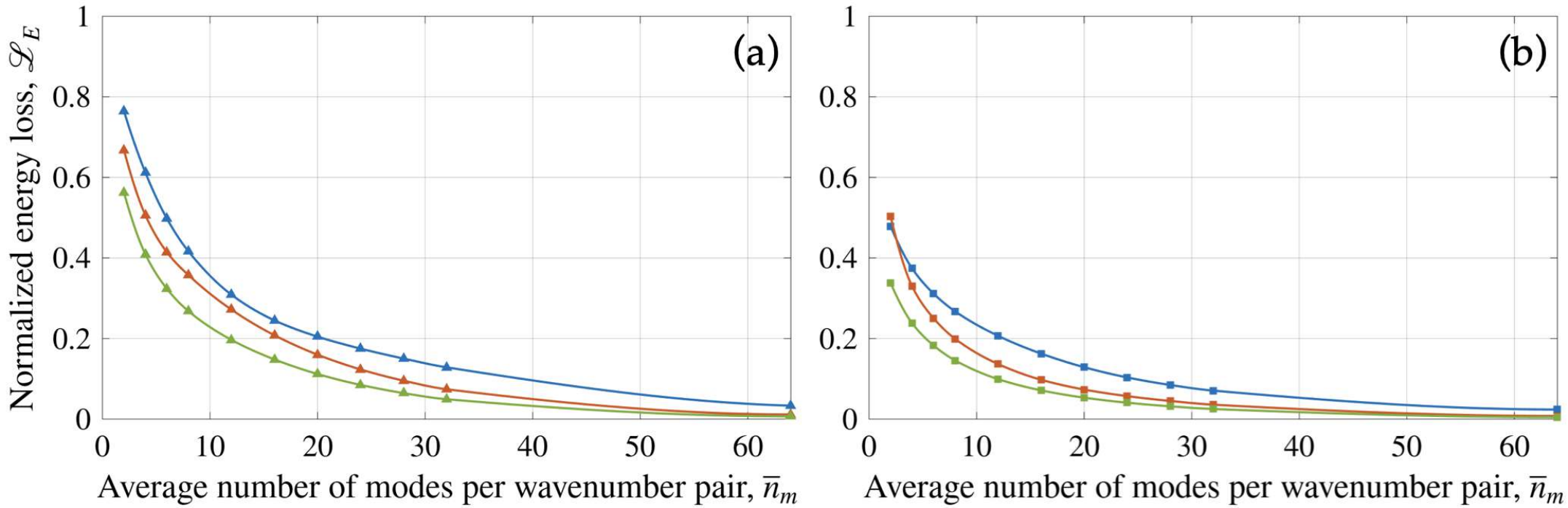}
    \caption{
    Normalized energy loss at $\Rey_{\tau}\approx550$. Blue curves correspond to controllability modes without eddy viscosity, while red curves include the eddy viscosity profile (Cess model). Green curves correspond to POD projections and provide the observed lower-bound reference. (a) corresponds to fixed number of modes assigned to each $(\alpha,\beta)$ pair. In (b), the modes are selected according to an eigenvalue ranking.
    }
    \label{fig:ret550_loss}
\end{figure}

\begin{figure}[htb!]
    \centering
    \includegraphics[width=0.95\textwidth]{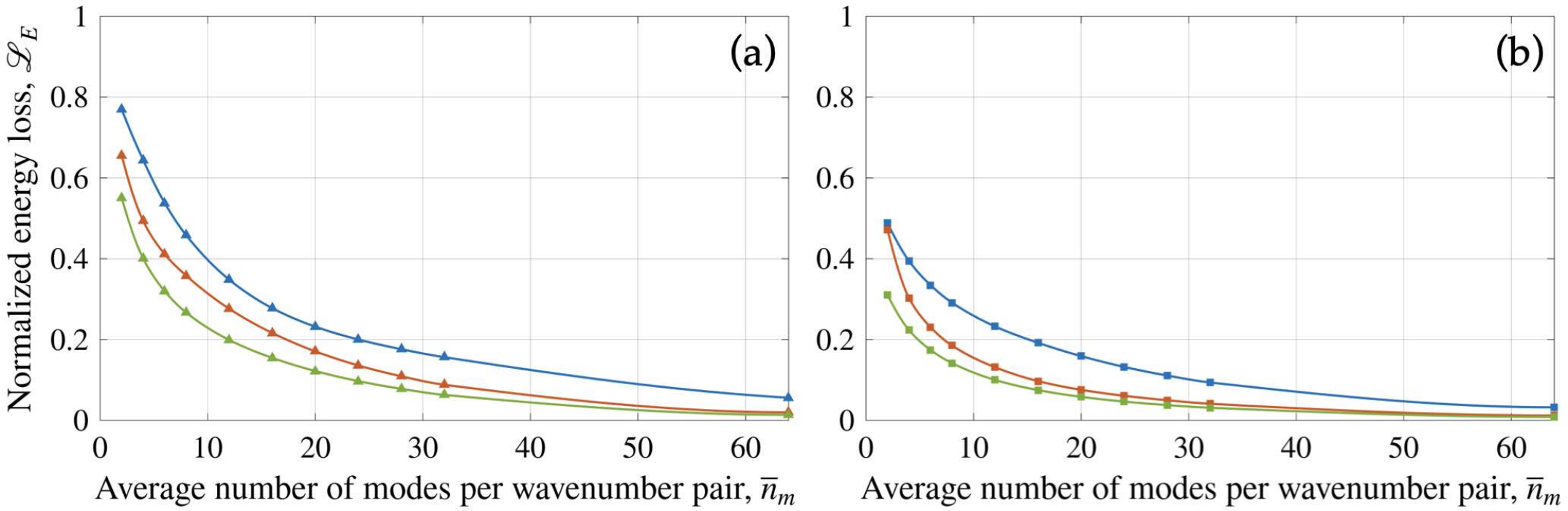}
    \caption{
    Normalized energy loss at $\Rey_{\tau}\approx1000$. Blue curves correspond to controllability modes without eddy viscosity, while red curves include the eddy viscosity profile (Cess model). Green curves correspond to POD projections and provide the observed lower-bound reference. (a) corresponds to fixed number of modes assigned to each $(\alpha,\beta)$ pair. In (b), the modes are selected according to an eigenvalue ranking.
    }
    \label{fig:ret950_loss}
\end{figure}

Figures~\ref{fig:ret180_loss}-\ref{fig:ret950_loss} compare the fractional kinetic energy loss obtained with the molecular viscosity and Cess-based controllability modes at the three Reynolds-numbers. The uniform and globally ranked selections are compared at equal total basis dimension, using the POD results defined in \S\ref{sec:basis_construction} as the corresponding optimal data-driven reference.

At $\Rey_\tau\approx180$, the benefit of the eddy viscosity formulation depends strongly on basis size. For the uniform allocation in Figure~\ref{fig:ret180_loss}(a), the molecular viscosity basis produces a lower reconstruction loss up to approximately 8 modes per wavenumber pair, after which the Cess-based basis becomes more accurate. The globally ranked selection, Figure~\ref{fig:ret180_loss}(b), exhibits the same qualitative crossover, but at a smaller basis size.

At higher Reynolds numbers, the inclusion of the Cess profile generally improves reconstruction performance, with the globally ranked basis yielding losses closer to the POD reference as the basis size increases. For $\Rey_\tau\approx550$, the crossover behaviour is confined to a much smaller range of basis sizes. Under global ranking, Figure~\ref{fig:ret550_loss}(b) shows an intersection at the low-dimensional region, with the molecular viscosity basis providing a slightly lower loss than the turbulent viscosity basis. After this, the Cess-based formulation gives the more accurate reconstruction. 
The same tendency becomes clearer at $\Rey_\tau\approx1000$. For the uniform allocation, Figure~\ref{fig:ret950_loss}(a) shows that the Cess-based modes provide the lower reconstruction loss. Figure~\ref{fig:ret950_loss}(b) shows nearly identical losses for the two controllability bases at small basis sizes, followed by a progressively lower loss for the Cess-based formulation as additional modes are retained.

These results show that within the spectral domain retained for each Reynolds-number case, the benefit of introducing the Cess profile depends not only on Reynolds-number and basis dimension, but also on how the available modal degrees of freedom are distributed across wavenumber space. The differences between the two operators are less systematic when an equal number of modes is imposed at every wavenumber pair. By contrast, global ranking allows those wavenumber pairs associated with the largest controllability eigenvalues to receive a larger fraction of the available basis, and the advantage of the Cess-based formulation then becomes markedly more consistent, particularly at $\Rey_\tau\approx550$ and $1000$.

The ability of mean-flow-based controllability modes to provide low-dimensional representations of turbulent channel flow is consistent with the reconstruction results reported by \citet{herrmann2023jfm} for a minimal channel. The present results extend that observation by showing that the reconstruction performance also depends appreciably on the turbulence model incorporated into the linear operator and on the strategy used to allocate modes across the wavenumber domain.
The improved performance obtained with the Cess-based operator is also consistent with previous resolvent studies showing that eddy viscosity enhanced mean-flow linear models can provide a more representative description of energetic turbulent fluctuations \citep{morra2019jfm,morra2021jfm,symon2023prf}. These improvements have been reported in terms of spatio-temporal spectra, energetic wave speeds, and agreement between resolvent and SPOD mode shapes. The present results show that this effect also carries over to controllability bases: modifying the linear operator changes the controllability Gramian, and therefore the ordering and structure of its eigenvectors, resulting in lower reconstruction losses and improved recovery of the energy spectral density.
The crossover regions observed for the uniform allocation and at the lowest Reynolds-number also show that the eddy viscosity correction does not improve every truncated controllability subspace uniformly. This is consistent with the limitations identified in energy-based analyses of eddy viscosity enhanced linear models: the additional dissipation can represent the net effect of nonlinear interactions for some energetic structures, but it does not reproduce the conservative redistribution of energy among all scales \citep{symon2021jfm}. The global energy loss curves alone, however, cannot determine which scales or velocity components are responsible for the favourable and unfavourable regimes observed here. This motivates the spectral analysis considered next.

\subsection{Spectral reconstruction across wall-normal locations}
\label{sec:results_spectra}
For the remainder of the detailed spectral analysis, we focus on the $\Rey_\tau\approx550$ case, while the corresponding results for $\Rey_\tau\approx180$ and $1000$ are reported in Appendix~\ref{appA}. The eigenvalue ranked bases are considered because the global reconstruction analysis showed the clearest and most systematic differences between the molecular and Cess-based formulations under this selection strategy.

\begin{figure}[htb!]
    \centering
    \includegraphics[width=0.95\textwidth]
    {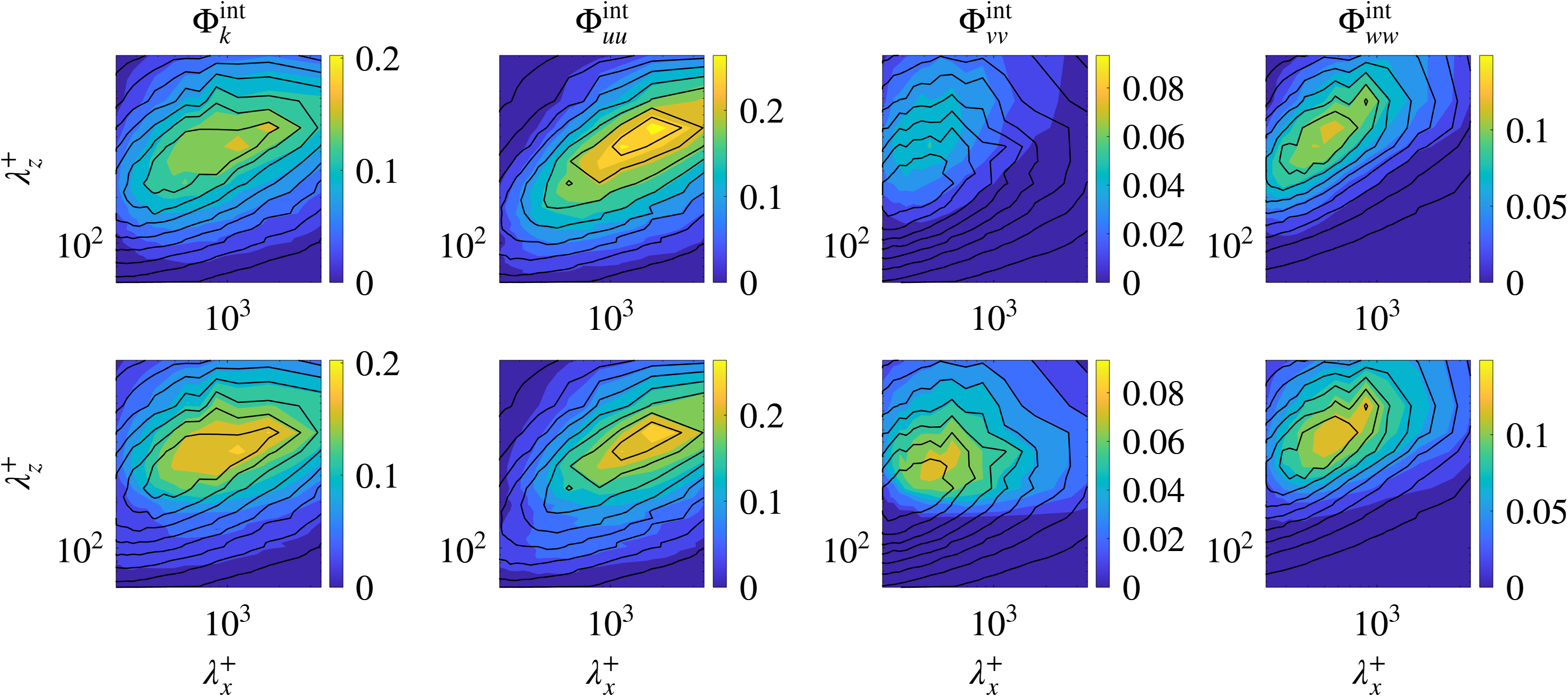}
   \caption{Wall-normal-integrated premultiplied spectra at $\Rey_{\tau}\approx550$ for projections onto an average of 8 eigenvalue-ranked controllability modes per wavenumber pair. In each subfigure, the upper row corresponds to modes computed without the eddy viscosity profile, whereas the lower row corresponds to modes computed with the Cess eddy viscosity profile. From left to right, the columns show the $\Phi_k^{\mathrm{int}}$, $\Phi_{uu}^{\mathrm{int}}$, $\Phi_{vv}^{\mathrm{int}}$, and $\Phi_{ww}^{\mathrm{int}}$ spectra, respectively. Overlaid contours indicate the corresponding DNS reference spectra.}
    \label{fig:ret550_psd_ranked}
\end{figure}

\begin{figure}[htb!]
    \centering
    \includegraphics[width=0.95\textwidth]
    {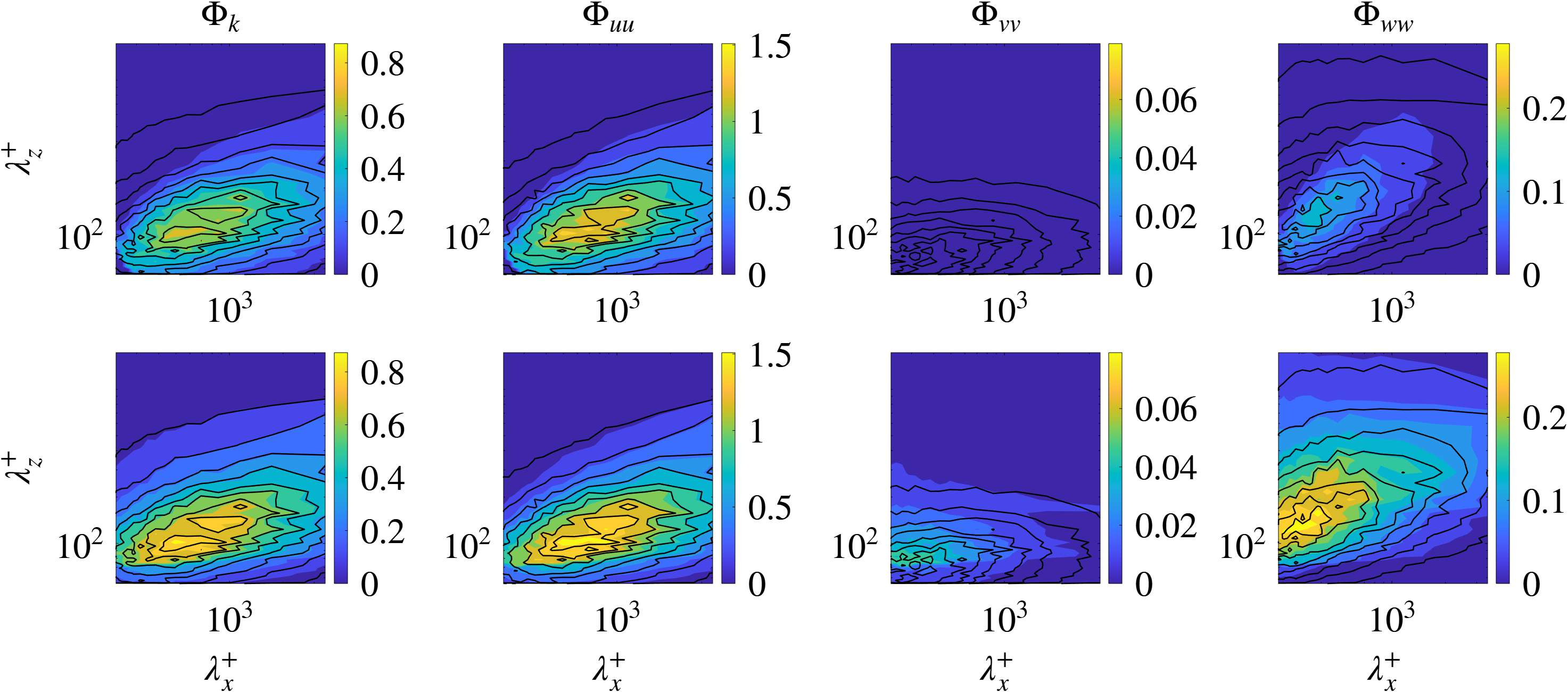}
    \caption{Premultiplied spectra at
    $\Rey_{\tau}\approx550$ and $y^+\approx15$ for projections onto an average of 8 eigenvalue-ranked controllability modes per wavenumber pair. In each subfigure, the upper row corresponds to modes computed without the eddy viscosity profile, whereas the lower row corresponds to modes computed with the Cess eddy viscosity profile. From left to right, the columns show the $\Phi_k$, $\Phi_{uu}$, $\Phi_{vv}$, and $\Phi_{ww}$ spectra, respectively. Overlaid contours indicate the corresponding DNS reference spectra.}
    \label{fig:ret550_psd_ranked_yplus15}
\end{figure}

\begin{figure}[htb!]
    \centering
    \includegraphics[width=0.95\textwidth]
    {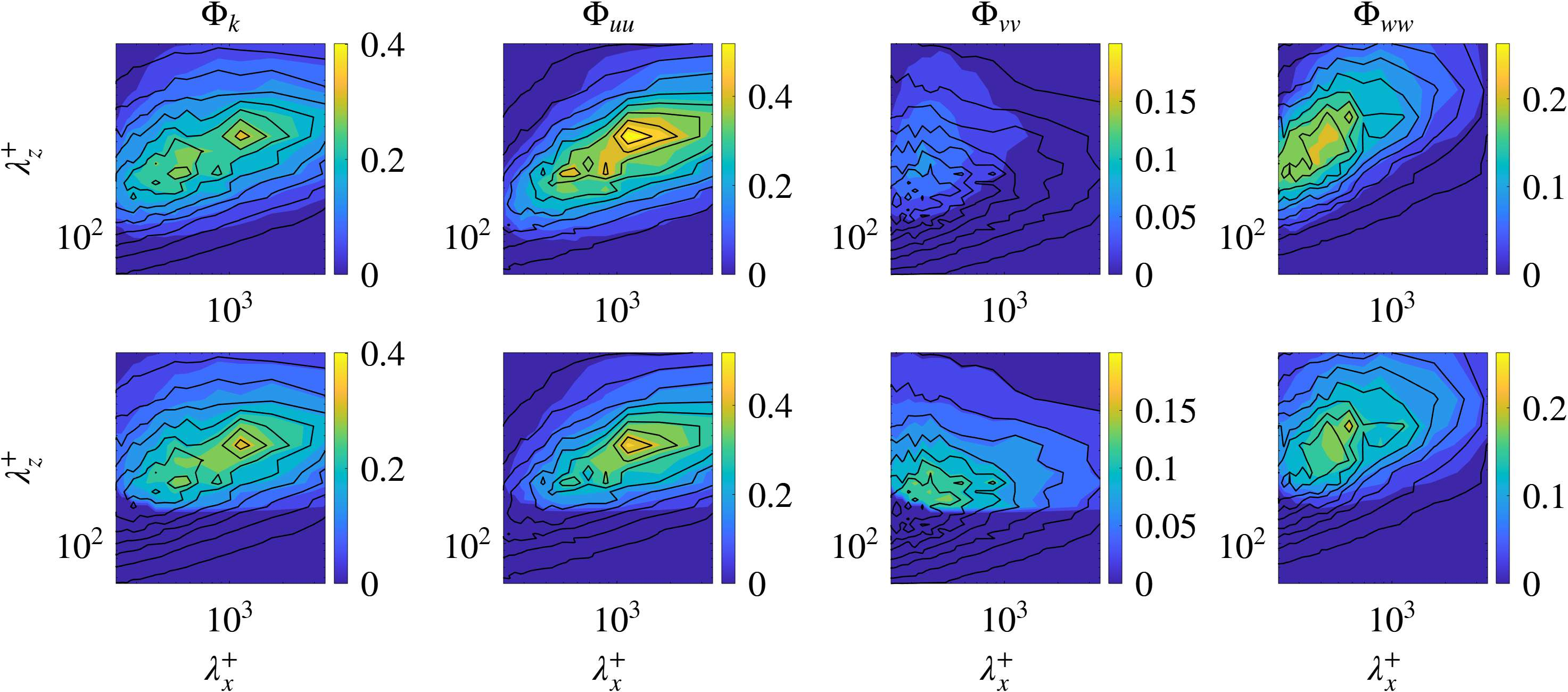}
    \caption{Premultiplied spectra at
    $\Rey_{\tau}\approx550$ and $y^+\approx100$ for projections onto an average of 8 eigenvalue-ranked controllability modes per wavenumber pair. In each subfigure, the upper row corresponds to modes computed without the eddy viscosity profile, whereas the lower row corresponds to modes computed with the Cess eddy viscosity profile. From left to right, the columns show the $\Phi_k$, $\Phi_{uu}$, $\Phi_{vv}$, and $\Phi_{ww}$ spectra, respectively. Overlaid contours indicate the corresponding DNS reference spectra.}
    \label{fig:ret550_psd_ranked_yplus100}
\end{figure}

\begin{figure}[htb!]
    \centering
    \includegraphics[width=0.95\textwidth]
    {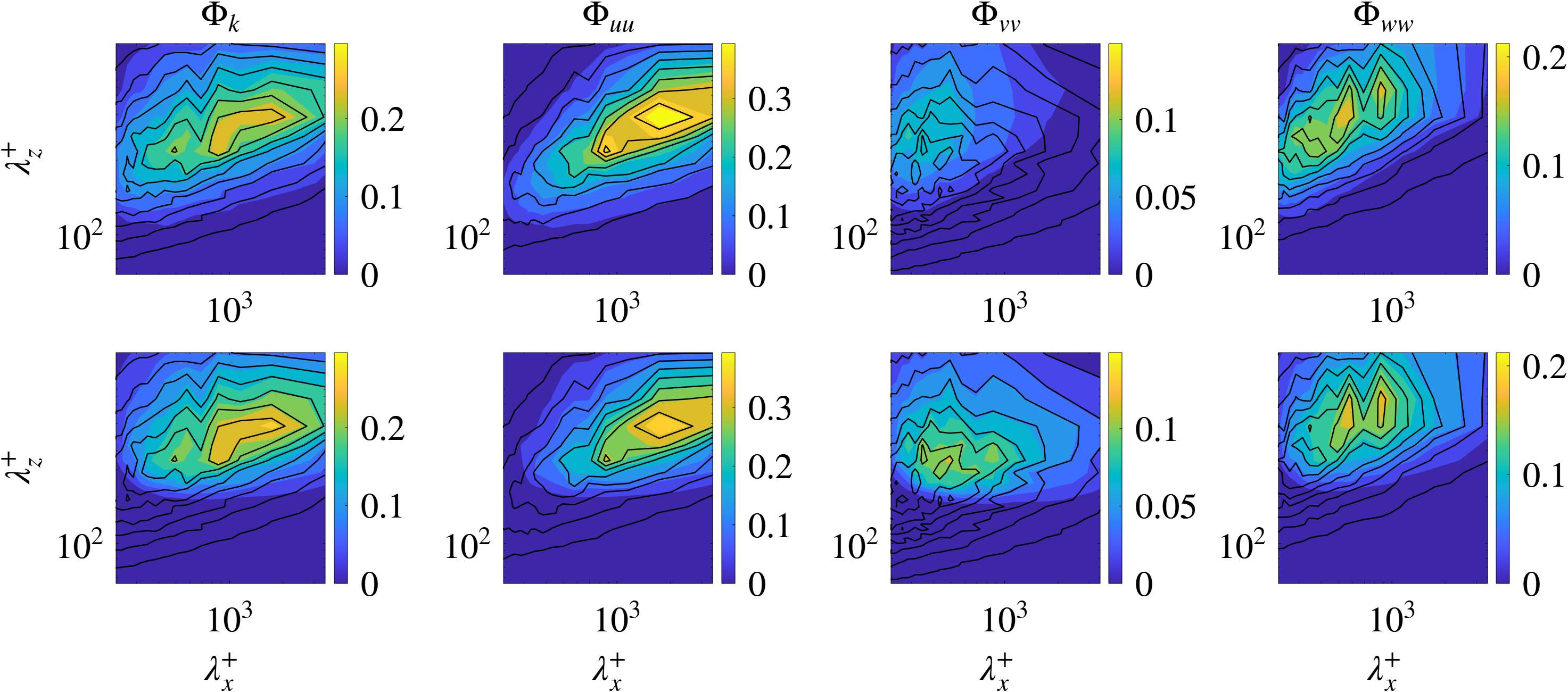}
    \caption{Premultiplied spectra at
    $\Rey_{\tau}\approx550$ and $y^+\approx200$ for projections onto an average of 8 eigenvalue-ranked controllability modes per wavenumber pair. In each subfigure, the upper row corresponds to modes computed without the eddy viscosity profile, whereas the lower row corresponds to modes computed with the Cess eddy viscosity profile. From left to right, the columns show the $\Phi_k$, $\Phi_{uu}$, $\Phi_{vv}$, and $\Phi_{ww}$ spectra, respectively. Overlaid contours indicate the corresponding DNS reference spectra.}
    \label{fig:ret550_psd_ranked_yplus200}
\end{figure}

Figures~\ref{fig:ret550_psd_ranked}-\ref{fig:ret550_psd_ranked_yplus200} compare the premultiplied spectra of the reconstructed velocity fields with the DNS reference. The wall-normal-integrated spectra first provide an overall view of how the reconstructed energy is distributed across spatial scales, after which the spectra at $y^+\approx15$, $100$, and $200$ are used to identify where the differences between the two modal families originate.
The wall-normal-integrated spectra in Figure~\ref{fig:ret550_psd_ranked} show that the lower global reconstruction loss obtained with the Cess-based modes is accompanied by  differences in the recovered energy spectral density. These differences are quantified in Table~\ref{tab:statistical_fidelity}, which reports the global captured energy and integrated spectral errors for globally ranked bases with $\overline{n}_m=8$. The Cess-based formulation captures more energy in all three Reynolds-number cases and substantially reduces the spectral errors of the wall-normal and spanwise velocity components. However, the molecular viscosity basis provides a lower integrated error for the streamwise component. Thus, the improvement in global energy retention does not imply uniformly lower spectral errors across all velocity components.

\begin{table}
    \begin{center}
    \begin{tabular}{llcccc}
        \hline
        $\Rey_\tau$
        & Basis
        & $R_E$ (\%)
        & $\mathcal{E}_{uu}^{\mathrm{int}}$ (\%)
        & $\mathcal{E}_{vv}^{\mathrm{int}}$ (\%)
        & $\mathcal{E}_{ww}^{\mathrm{int}}$ (\%)
        \\
        \hline
        180  & Molecular & 82.27 &  8.93 & 52.86 & 31.97 \\
        180  & Cess      & 85.93 & 13.65 & 21.15 & 17.40 \\
        550  & Molecular & 73.25 & 15.15 & 59.72 & 40.96 \\
        550  & Cess      & 80.07 & 19.37 & 30.08 & 25.12 \\
        1000 & Molecular & 70.88 & 18.49 & 65.71 & 44.80 \\
        1000 & Cess      & 81.49 & 20.04 & 29.91 & 25.03 \\
        \hline
    \end{tabular}
    \caption{
        Mean captured kinetic energy and normalized
        wall-normal-integrated spectral errors for
        globally ranked controllability bases with
        $\overline{n}_m=8$.
        The captured energy $R_E$ is evaluated over
        the retained Fourier representation, while
        the component-wise spectral errors are
        evaluated over the positive-wavenumber quadrant.
        All quantities are reported as percentages.
    }
    \label{tab:statistical_fidelity}
    \end{center}
\end{table}

This behaviour is consistent with previous studies showing that eddy viscosity enhanced mean-flow operators can improve the spectral localization of energetic turbulent structures \citep{morra2019jfm,morra2021jfm,symon2023prf}. The present result extends this observation to controllability-based reconstructions of DNS fluctuations: modifying the linear operator changes the resulting controllability modes and, consequently, the energy spectral density recovered by their truncated subspaces.

The near-wall spectra in Figure~\ref{fig:ret550_psd_ranked_yplus15} exhibit the clearest benefit of the Cess-based formulation. The molecular viscosity reconstruction captures only a limited portion of the spanwise spectrum, whereas the Cess-based modes recover a substantially broader energetic region and reproduce its localization more accurately. Including the Cess profile improves all three velocity components, with the wall-normal and spanwise spectra showing a particularly strong gain. At the same time, the streamwise spectra remain well aligned with the DNS reference. The Cess-based basis therefore reaches a comparatively faithful representation of the near-wall spectral organization. The strong near-wall improvement is qualitatively consistent with the enhanced localization obtained with eddy viscosity-based resolvent operators in previous channel flow studies \citep{morra2019jfm,morra2021jfm}. In the present setting, this improvement appears after integrating the linear response over frequency to construct the controllability Gramian, indicating that the modified operator also changes the low-dimensional subspaces preferentially retained by the controllability hierarchy.

The behaviour is less uniform at $y^+\approx100$, as shown in Figure~\ref{fig:ret550_psd_ranked_yplus100}. The molecular viscosity reconstruction spans a broader portion of the energetic regions of the streamwise and spanwise spectra, whereas the Cess-based formulation provides the more accurate representation of the wall-normal component. 
The streamwise and spanwise peaks, however, remain weaker than those of the molecular viscosity reconstruction.
At $y^+\approx200$, Figure~\ref{fig:ret550_psd_ranked_yplus200}, the two modal families again provide comparable reconstructions, with a slight advantage for the molecular viscosity formulation when reconstructing the streamwise component of the spectrum. The Cess-based modes then recover the wall-normal spectrum more accurately in both spectral extent and peak magnitude, while also improving the agreement of the spanwise spectrum with the DNS contours. The streamwise component extends to a wider region for the molecular viscosity formulation than for the eddy viscosity one. Thus, the benefit of the Cess-based basis at this location emerges primarily through the wall-normal and spanwise components.

The spectral comparisons reveal that the effect of the eddy viscosity modification depends on wall-normal location and velocity component. At $y^+\approx15$, the Cess-based basis reduces the streamwise spectral error from $27.0\%$ to $9.8\%$ and the spanwise error from $74.0\%$ to $22.6\%$. At $y^+\approx100$ and $200$, however, the molecular viscosity basis provides lower errors for the streamwise component, whereas the Cess-based formulation retains its advantage for the wall-normal and spanwise components. This behaviour is consistent with previous analyses showing that the agreement obtained with eddy viscosity enhanced linear models varies across spatial scales, wall-normal regions, and statistical quantities \citep{abootorabi2023jfm,holford2024colourjfm}. From an energetic perspective, this non-uniformity is also compatible with the interpretation of \citet{symon2021jfm}: an eddy viscosity closure can represent the net nonlinear energy loss experienced by strongly energy producing structures, but cannot reproduce the conservative redistribution of energy among all turbulent scales. The present results show that these limitations persist when the same operators are used to construct controllability bases.

The Fourier analysis therefore identifies where the two modal families differ in their reconstruction of the DNS, but it does not reveal how the globally ranked modes are distributed among the corresponding wavenumber pairs. To determine whether the differences observed above are associated with a systematic reorganization of the controllability hierarchy, we next examine the spectral distribution of the modes selected by the global ranking.

\subsection{Distribution of globally selected modes}
\label{sec:results_mode_distribution}

\begin{figure}[htb!]
    \centering
    \includegraphics[width=0.95\textwidth]
    {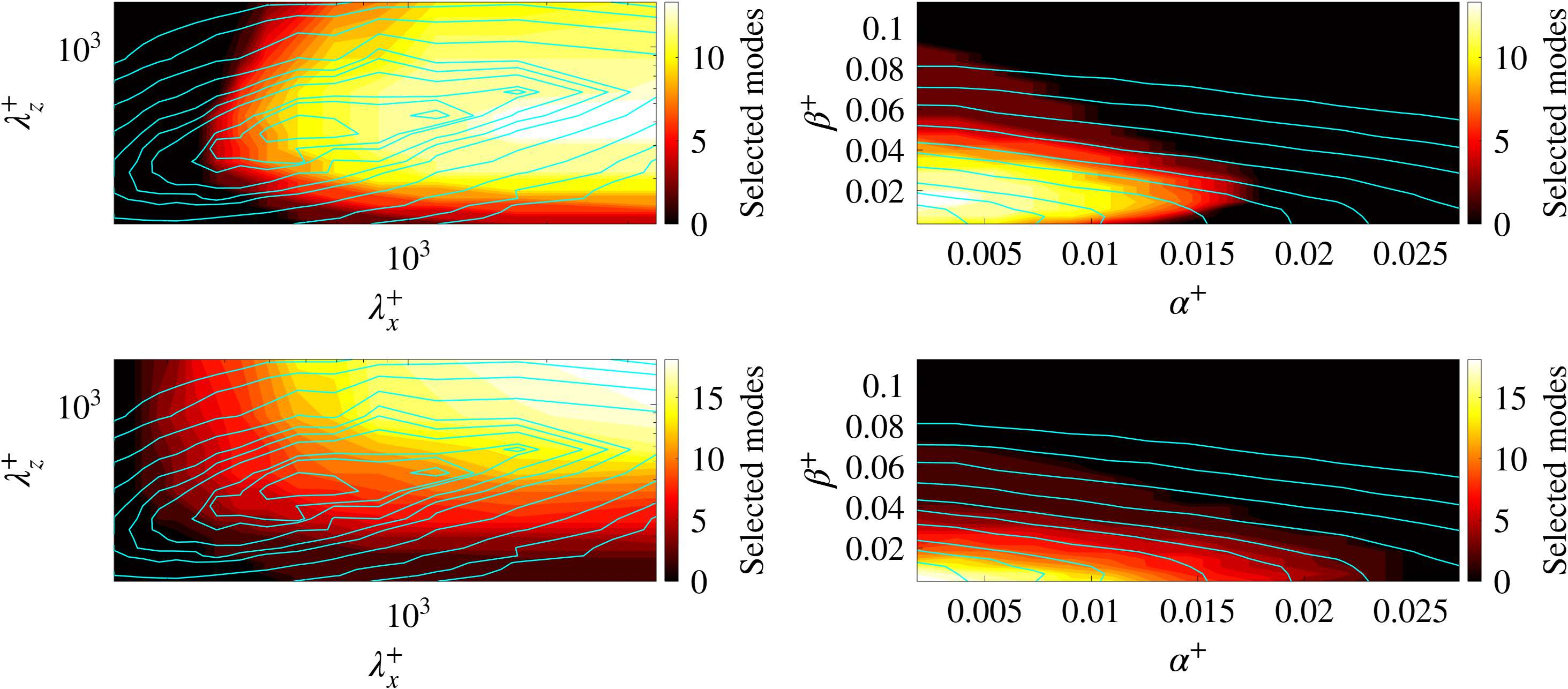}
    \label{fig:ret550_2modes_distribution}
    \caption{
    Distribution of globally selected controllability modes at $\Rey_{\tau}\approx550$. An average of 2 modes per wavenumber pair is retained. The upper row corresponds to the molecular viscosity basis and the lower row to the Cess-based basis. The left column shows the mode count distribution in $(\lambda_x^+,\lambda_z^+)$ coordinates together with contours of the  wall-normal-integrated premultiplied DNS TKE spectrum, whereas the right column shows the corresponding distribution in $(\alpha^+,\beta^+)$ coordinates together with the non-premultiplied DNS TKE spectrum.
    }

    \label{fig:ret550_modes_distrib}
\end{figure}

Figure~\ref{fig:ret550_modes_distrib} shows how the globally ranked controllability modes are distributed across wavenumber space for $\Rey_\tau\approx550$, with an average of two modes retained per wavenumber pair. The actual number assigned to each pair is determined by the global controllability eigenvalue ranking and is therefore non-uniform. The mode-count distributions are shown in both wavelength and wavenumber coordinates, with contours of the wall-normal-integrated DNS TKE spectrum superimposed to identify the energy-containing regions. This provides a qualitative assessment of whether the global controllability ranking preferentially allocates modes to regions where the DNS energy is concentrated, rather than directly quantifying the DNS energy captured by individual modes. The energy retained by the resulting projections is evaluated separately through the reconstruction losses in \S\ref{sec:results_energy_loss}, with representative captured-energy values for $\overline{n}_m=8$ reported in Table~\ref{tab:statistical_fidelity}.

The two operators produce noticeably different allocations of the globally selected modes. For the Cess-based basis, a larger fraction of the retained modes is assigned to wavenumber pairs that overlap the energetic region of the DNS spectrum. In wavelength coordinates, differences are observed in both directions: the Cess-based hierarchy extends towards larger $\lambda_x^+$ and smaller $\lambda_z^+$, whereas the molecular viscosity hierarchy remains more concentrated at smaller streamwise wavelengths and larger spanwise wavelengths. 

This redistribution provides a direct link between the global reconstruction results of \S\ref{sec:results_energy_loss} and the spectral differences identified in \S\ref{sec:results_spectra}. The improved performance of the globally ranked Cess-based basis is accompanied by a different allocation of modal degrees of freedom across spectral space, rather than simply by an improvement of the local modal representation at every wavenumber pair. In particular, the Cess operator alters which wavenumber pairs appear earliest in the global controllability hierarchy.

The predominantly spanwise character of this reorganization is qualitatively consistent with previous evidence that the influence of eddy viscosity modelling in mean-flow-based linear analyses can depend strongly on wavelength, with particularly pronounced sensitivity to the spanwise scale \citep{ying2024jfm}. The present result is distinct in that no wavelength dependent eddy viscosity is used here: the same Cess profile is used for every wavenumber pair. Nevertheless, its inclusion modifies the controllability eigenvalue hierarchy in a wavenumber dependent manner, producing the strongest visible redistribution along the spanwise direction.

The mode count distributions establish that the two operators allocate their globally ranked modes differently across spatial scales, but they do not indicate whether the corresponding reconstructed fluctuations also differ in their convective organization. We therefore examine next the streamwise velocity energy distribution in the $(y^+,c^+)$ plane for representative near-wall and larger-scale wavelength pairs.

\subsection{Wave speed organization}
\label{sec:results_wave_speed}

\begin{figure}[htb!]
    \centering
    \includegraphics[width=0.85\textwidth]{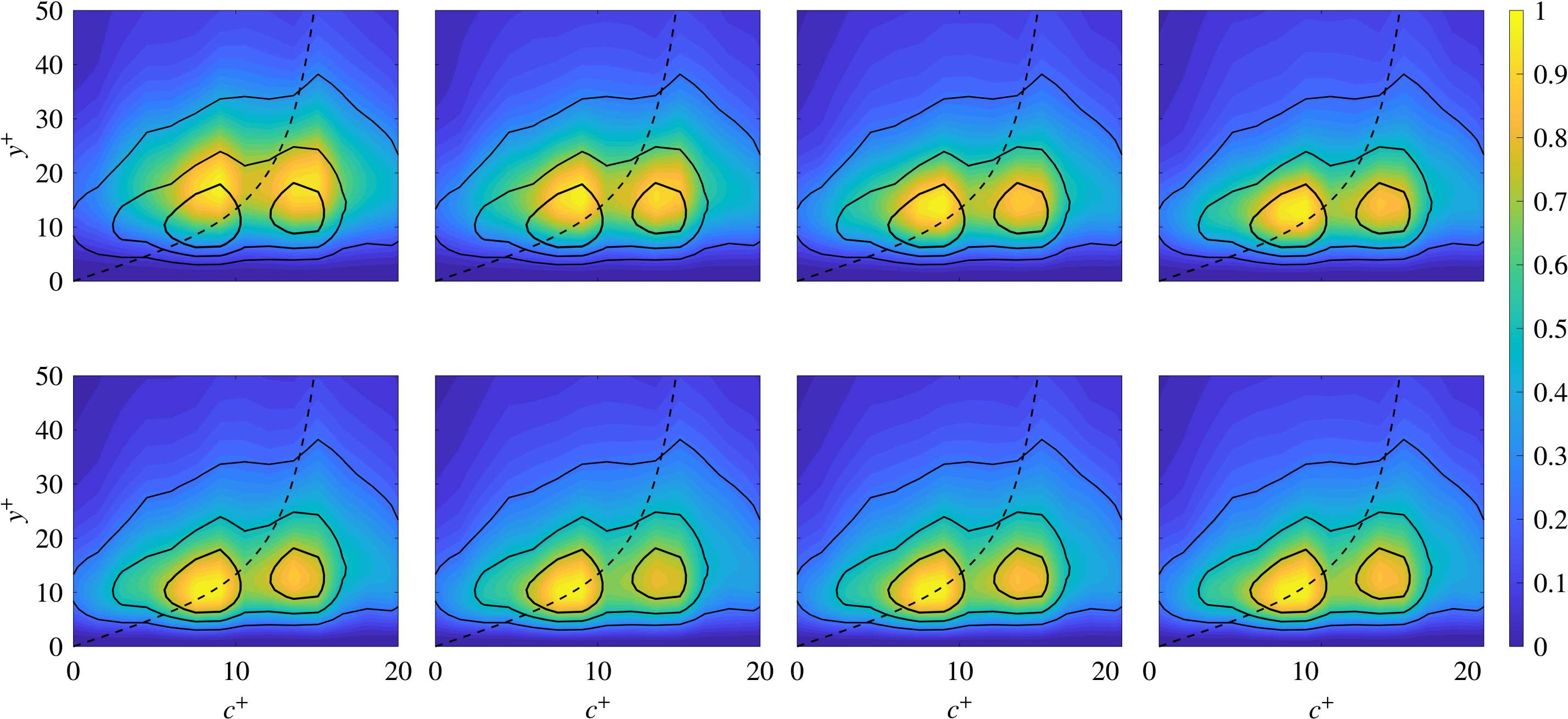}
    \caption{
    Normalized streamwise-velocity wave speed distributions at $\Rey_{\tau}\approx550$ for the representative near-wall wavelength pair. The upper row corresponds to the molecular viscosity basis and the lower row to the Cess-based basis. Solid black contours indicate the DNS reference at $25\%$, $50\%$ and $75\%$ levels, while the reconstructed distributions are obtained from the molecular viscosity and Cess-based controllability bases. From left to right, the number of retained modes at the selected wavenumber pair increases as $n_m$ = 8, 16, 32 and 64 modes per wavenumber pair, respectively. The dashed curve represents the turbulent mean velocity profile $U^+(y^+)$.
    }
    \label{fig:ret550_wavespeed_NW}
\end{figure}

\begin{figure}[htb!]
    \centering
    \includegraphics[width=0.85\textwidth]{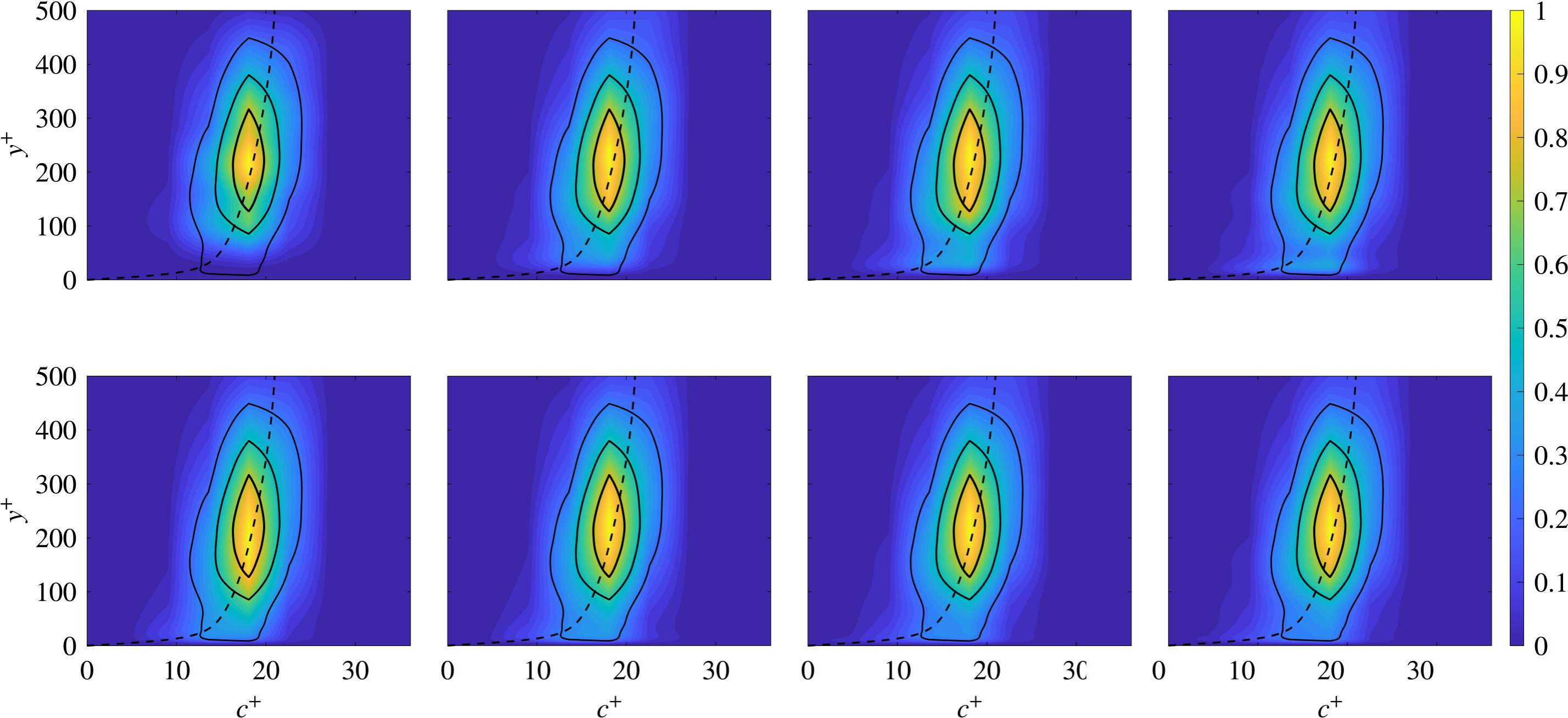}
    \caption{
    Normalized streamwise-velocity wave speed distributions at $\Rey_{\tau}\approx550$ for the representative larger-scale wavelength pair. The upper row corresponds to the molecular viscosity basis and the lower row to the Cess-based basis. Solid black contours indicate the DNS reference at $25\%$, $50\%$ and $75\%$ levels, while the reconstructed distributions are obtained from the molecular viscosity and Cess-based controllability bases. From left to right, the number of retained modes at the selected wavenumber pair increases as $n_m$ = 8, 16, 32 and 64 modes per wavenumber pair, respectively. The dashed curve represents the turbulent mean velocity profile $U^+(y^+)$.
    }
    \label{fig:ret550_wavespeed_LE}
\end{figure}

Figures~\ref{fig:ret550_wavespeed_NW} and~\ref{fig:ret550_wavespeed_LE} compare the normalized streamwise velocity wave speed distributions computed from the DNS time series and their projections onto the two controllability bases at $\Rey_\tau\approx550$. These distributions characterize the temporal content retained after projection, rather than phase speeds predicted by an independently evolved reduced-order model. The analysis considers the representative near-wall and larger-scale wavelength pairs defined in \S\ref{sec:wavenumber_spectra}. For each selected wavenumber pair, the leading $n_m$ controllability modes are retained according to their eigenvalue ordering, with the same $n_m$ used for both the molecular and Cess-based formulations. Because each distribution is normalized by its own maximum, the comparison focuses on the location, shape, and wall-normal extent of the dominant spectral region rather than on its absolute energy. 

For the near-wall wavelength pair, the Cess-based formulation provides a substantially more compact reconstruction of the dominant wave speed region. As the basis size increases, its contours approach the DNS reference more rapidly in both $c^+$ and $y^+$. By contrast, the molecular viscosity reconstruction remains extended towards larger phase speeds and higher wall-normal positions over a wider range of basis sizes. The Cess-based modes therefore recover more accurately the characteristic wave speed range and wall-normal position of the near-wall fluctuations.

The concentration of the reconstructed energy near the mean velocity curve is consistent with the critical-layer interpretation commonly used in resolvent descriptions of wall turbulence \citep{mckeon2010jfm}. The Cess-based modes recover this localization with fewer retained modes, qualitatively consistent with previous resolvent studies in which eddy viscosity enhanced operators produced more localized and DNS-like energetic responses \citep{morra2021jfm}.


The larger-scale wavelength pair exhibits a different behaviour. Both the molecular-viscosity and Cess-based reconstructions show a similar degree of agreement with the DNS contours, with no appreciable advantage associated with either formulation. Furthermore, increasing the number of retained modes produces only minor changes in the reconstructed distributions, indicating that the dominant features are already captured at relatively low basis dimensions. Thus, unlike the near-wall wavelength pair, the larger-scale fluctuations considered here show limited sensitivity to both the effective-viscosity model and the number of retained modes.

The contrast between the two wavelength pairs reinforces the scale-dependent behaviour identified from the energy spectral density and mode distributions. Eddy viscosity does not produce a uniform displacement of the reconstructed wave speed distribution towards the DNS reference. Instead, its effect depends on the spatial scale under consideration: for the near-wall pair, it substantially improves the localization at low basis dimensions, whereas for the larger-scale pair, both formulations exhibit comparable agreement with the DNS, with little variation as additional modes are retained. This behaviour is consistent with the broader evidence that the influence of eddy viscosity modelling on mean-flow-based linear representations varies with scale \citep{morra2021jfm,symon2023prf}.

Together, the four diagnostics considered in this section show that the effect of the Cess profile is fundamentally a reorganization of the controllability representation rather than a uniform improvement of every mode or scale. The modified operator changes the global modal ranking, redistributes the retained basis across wavenumber space, and alters the recovered energy spectral density as well as the location and wall-normal extent of the dominant regions in wave speed space. These changes generally improve the representation of energetic near-wall motions, while their benefit becomes less systematic for other wall-normal regions and larger spatial scales.

\section{Conclusions}

This work characterized the energetic, spatial, and selected temporal statistics retained when DNS velocity fluctuations in turbulent channel flow are orthogonally projected onto mean-flow-based controllability subspaces. Building on previous applications of controllability modes for reconstruction and reduced-order modelling \citep{herrmann2023jfm,cavalieri2022prf}, controllability modes were obtained here from Orr--Sommerfeld/Squire operators formulated with molecular viscosity alone and with a Cess eddy viscosity profile for $\Rey_\tau\approx180$, $550$, and $1000$. Their reconstruction performance was compared with POD under the same kinetic energy inner product using two mode selection strategies: a uniform allocation over wavenumber pairs and a global selection based on the controllability Gramian eigenvalue ranking.

The global energy loss analysis shows that reconstruction performance depends jointly on basis size, mode selection strategy, Reynolds-number, and the inclusion of eddy viscosity. Under uniform allocation, the molecular viscosity basis can provide lower losses over restricted low-dimensional ranges, whereas the Cess-based basis becomes more effective once sufficiently many modes are retained. The globally ranked selection produces a more systematic advantage for the Cess-based formulation particularly at $\Rey_\tau\approx550$ and $1000$. Moreover, for the globally ranked strategy, the Cess-based reconstruction becomes progressively closer to the corresponding POD reference at higher Reynolds number, within the respective retained spectral domains. The superior performance of the Cess-based formulation under global ranking is accompanied by a redistribution of the selected modes towards wavenumber pairs aligned with energetic DNS regions.

The Fourier analysis shows that the reduction in global reconstruction loss is not associated with a uniform improvement throughout the flow. At $\Rey_\tau\approx550$, the Cess-based formulation provides a more faithful wall-normal-integrated representation of the TKE spectrum, mainly through improved reconstruction of the wall-normal and spanwise velocity components and better alignment with the energetic regions of the DNS. The magnitude of this improvement nevertheless depends on wall-normal position and basis size. It is particularly pronounced in the near-wall region, whereas farther from the wall the molecular viscosity basis may retain an advantage for some velocity components when only a small number of modes is used. This non-uniform effect is consistent with previous observations that the performance of eddy viscosity enhanced mean-flow models depends on spatial scale, wall-normal location, and the quantity being represented \citep{symon2021jfm,abootorabi2023jfm,holford2024colourjfm}.

The global mode distributions and wave speed spectra reveal two complementary aspects of this non-uniform behaviour: the redistribution of modes across wavenumber space and the scale-dependent representation of the projected DNS fluctuations. Including the Cess profile shifts the global controllability hierarchy towards wavenumber pairs with longer streamwise and shorter spanwise wavelengths, which overlap more closely with energetic regions of the DNS. The wave speed analysis further shows that, for the representative near-wall wavelength pair, the Cess-based modes recover the DNS localization in the $(y^+,c^+)$ plane with fewer retained modes. For the larger-scale pair, both formulations provide comparable agreement with the DNS, with limited changes as additional modes are retained. These findings indicate that the benefits of incorporating eddy viscosity depend on spatial scale, consistent with previous evidence of wavelength-dependent sensitivity in mean-flow-linearized models (Ying et al. 2024).

From a physical perspective, the two formulations favour different spatial scales and wall-normal regions. The molecular viscosity basis preferentially selects modes associated with shorter streamwise and wider spanwise scales, whereas the Cess-based basis favours longer and narrower structures, with a more pronounced concentration of selected modes near the wall. This redistribution is accompanied by an overall improvement in reconstruction performance, particularly for the wall-normal and spanwise velocity components of the energy spectral density. The wave speed analysis further shows that the Cess-based modes provide substantially better agreement with the dominant near-wall motions observed in the DNS, both in their wall-normal localization and wave speed distributions. In contrast, both formulations exhibit comparable agreement for the representative larger-scale wavelength pair. The benefits of incorporating eddy viscosity are associated with a preferential representation of elongated near-wall motions, rather than a uniform improvement across all spatial scales.

Overall, the present study establishes which energetic and spatiotemporal features of DNS velocity fluctuations are retained by orthogonal projection onto controllability subspaces constructed from mean-flow-linearized operators. These findings concern the representational capacity of prescribed modal subspaces, rather than turbulence statistics autonomously generated by a reduced-order model. The comparison demonstrates that the Cess closure modifies both the local modal structures and their global allocation across wavenumber space, with improvements that depend on velocity component, wall-normal location, and spatial scale. Together, the captured-energy, spectral, and wave speed diagnostics provide a quantitative reference for assessing the suitability of these equation-based bases in future reduced-order modelling, sparse estimation, and flow control applications. 

These results motivate extending the formulation in two complementary directions. First, the scale-dependent effects observed here suggest investigating alternative eddy viscosity models beyond the prescribed Cess profile. Wavenumber-dependent formulations, such as that proposed by \citet{ying2024jfm}, provide a natural extension for assessing how scale-dependent viscosity corrections modify the controllability hierarchy. Another possibility is to consider mean-field consistent formulations, following the approach of \citet{vonsaldern2023aiaa}, in which the eddy viscosity is determined to satisfy the mean-flow equations rather than prescribed independently. Comparing these approaches would help establish whether the improvements observed here depend on the particular Cess profile or extend to alternative representations of unresolved turbulent stresses. Second, the full-state white-noise excitation used to construct the present controllability Gramians could be replaced by structured or coloured forcing models, consistent with previous work showing that the statistics of the effective nonlinear forcing play an important role in the response of mean-flow-linearized systems \citep{zare2017jfm,morra2021jfm,gupta2021jfm}. Finally, the reconstruction properties identified here provide a basis for evaluating these modal families in reduced-order modelling, sparse estimation, and flow control applications.

%
\begin{bmhead}[Acknowledgements]During the preparation of this manuscript, ChatGPT from OpenAI (GPT-5.3, GPT-5.4, GPT-5.5, GPT-5.6 Sol, GPT-6 Sol and GPT-6.2) was used between March and December 2026 to assist with English language editing, sentence and paragraph reformulation, and improvement of the clarity and readability of the text. Successive model versions were adopted as they became available. The tool was provided with original manuscript drafts written by the authors and used with their permission. All AI-assisted revisions were critically reviewed and edited by the authors, who take full responsibility for the accuracy, originality and scientific content of the manuscript.
\end{bmhead}
%
%
\begin{bmhead}[Funding] E.K. and A.V.G.C. were supported by the Coordenação de Aperfeiçoamento de Pessoal de Nível Superior - Brasil (CAPES) – Código de Financiamiento 001. E.K. and B.H. were supported by project ANID Fondecyt 1250693.
\end{bmhead}

\begin{bmhead}[Declaration of Interests] The authors report no conflict of interest.
\end{bmhead}
%
%
\begin{bmhead}[Author ORCIDs]\\
\orcidauthor{E. Kracht}{0009-0007-3574-6266};\\
\orcidauthor{A. V. G. Cavalieri}{0000-0003-4283-0232};\\
\orcidauthor{B. Herrmann}{0000-0001-9265-7437}.
\end{bmhead}
%

\begin{appen}

\section{Additional results for $\Rey_{\tau}\approx 180$ and $1000$}\label{appA}
This appendix complements the detailed $\Rey_\tau\approx550$ analysis presented in \S\ref{sec:results_spectra}--\ref{sec:results_wave_speed} with corresponding results for $\Rey_\tau\approx180$ and $1000$. We report wall-normal-integrated spectra, wave-speed distributions, and global modal allocations for both Reynolds-number cases, together with wall-normal-resolved spectra for $\Rey_{\tau}\approx 1000$. 

Figures~\ref{fig:ret180_psd_maxed} and \ref{fig:ret950_psd_maxed} show the wall-normal integrated premultiplied spectra for $\Rey_\tau\approx180$ and $1000$, respectively. At $\Rey_\tau\approx180$, the inclusion of the Cess profile provides a slightly more accurate overall reconstruction: although the formulation without the turbulent viscosity has a better representation of the streamwise component of the spectrum, the Cess-based formulation produces a better alignment of the wall-normal and spanwise spectrum with the DNS energetic region. 

At $\Rey_\tau\approx1000$,  a similar trend is observed: the Cess-based formulation recovers a larger portion of the energetic DNS region in the wall-normal velocity spectrum than the molecular-viscosity basis.

\begin{figure}[htb!]
    \centering
        \includegraphics[width=0.95\textwidth]
        {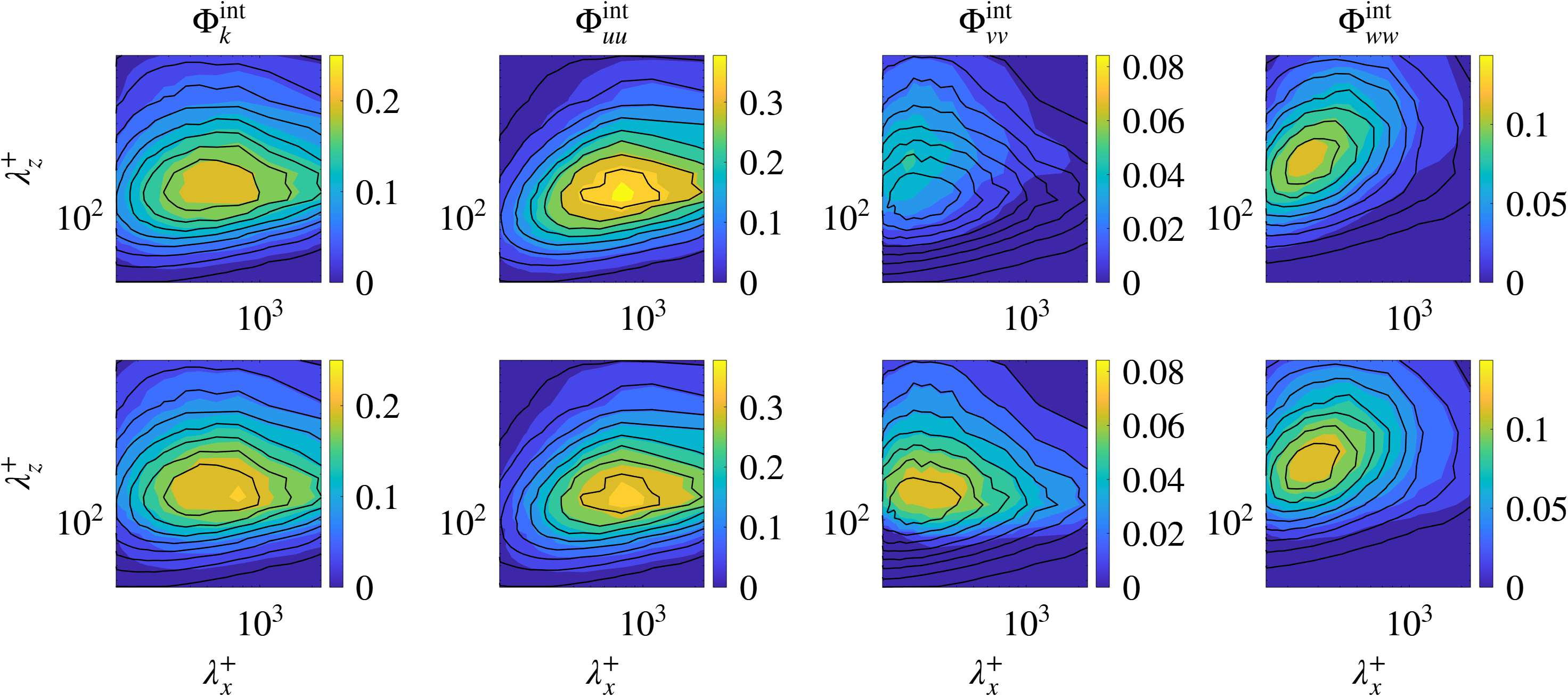}
        \label{fig:ret180_psd_8modes}

    \caption{Wall-normal-integrated premultiplied spectra at $\Rey_{\tau}\approx180$ for projections onto an average of 8 eigenvalue-ranked controllability modes per wavenumber pair. In each subfigure, the upper row corresponds to modes computed without the eddy viscosity profile, whereas the lower row corresponds to modes computed with the Cess eddy viscosity profile. From left to right, the columns show the $\Phi_k^{\mathrm{int}}$, $\Phi_{uu}^{\mathrm{int}}$, $\Phi_{vv}^{\mathrm{int}}$, and $\Phi_{ww}^{\mathrm{int}}$ spectra, respectively. Overlaid contours indicate the corresponding DNS reference spectra.
}

    \label{fig:ret180_psd_maxed}
\end{figure}

\begin{figure}[htb!]
    \centering
        \includegraphics[width=0.95\textwidth]
        {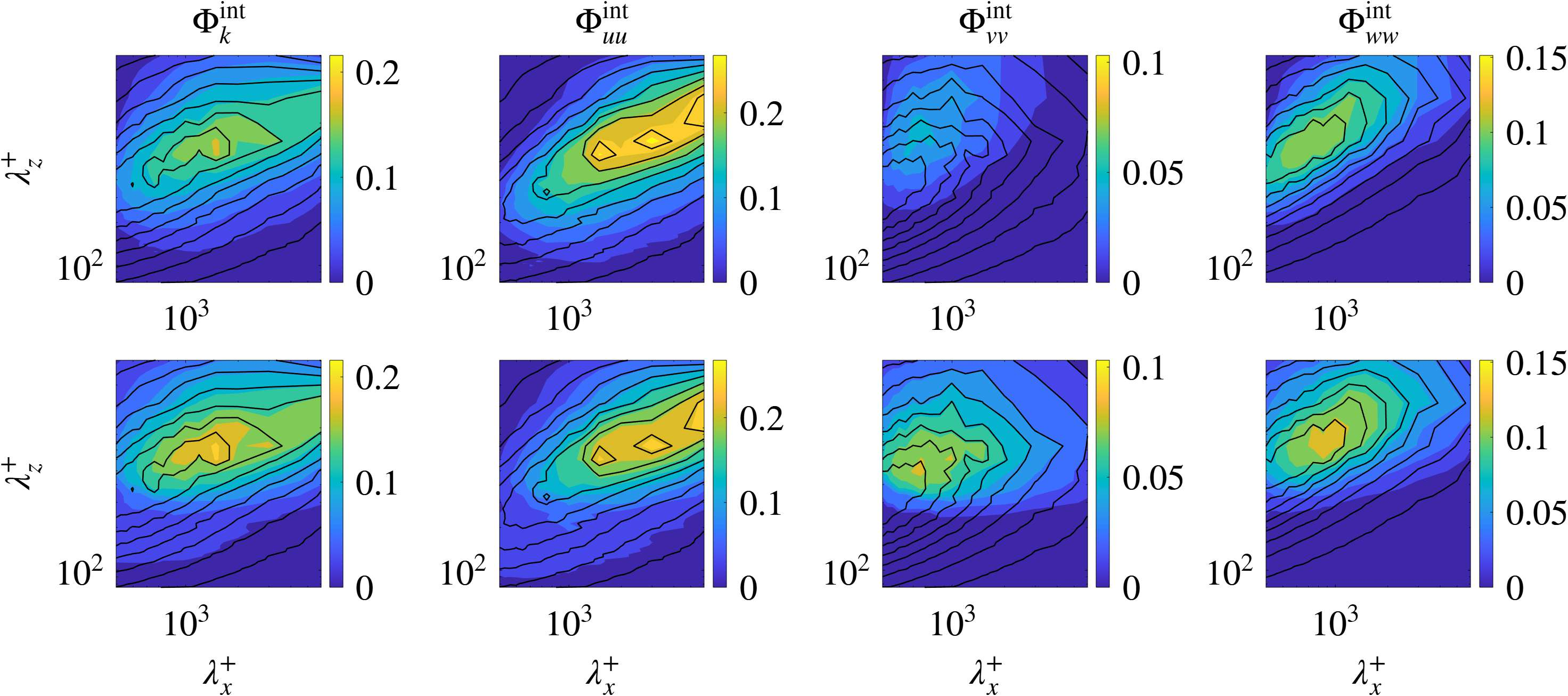}
        \label{fig:ret950_psd_16modes}
    \caption{Wall-normal-integrated premultiplied spectra at
    $\Rey_{\tau}\approx1000$ for projections onto an average of 8 eigenvalue-ranked controllability modes per wavenumber pair. In each subfigure, the upper row corresponds to modes computed without the eddy viscosity profile, whereas the lower row corresponds to modes computed with the Cess eddy viscosity profile. From left to right, the columns show the $\Phi_k^{\mathrm{int}}$, $\Phi_{uu}^{\mathrm{int}}$, $\Phi_{vv}^{\mathrm{int}}$, and $\Phi_{ww}^{\mathrm{int}}$ spectra, respectively. Overlaid contours indicate the corresponding DNS reference spectra.}

    \label{fig:ret950_psd_maxed}
\end{figure}

\begin{figure}[htb!]
    \centering
        \includegraphics[width=0.95\textwidth]
        {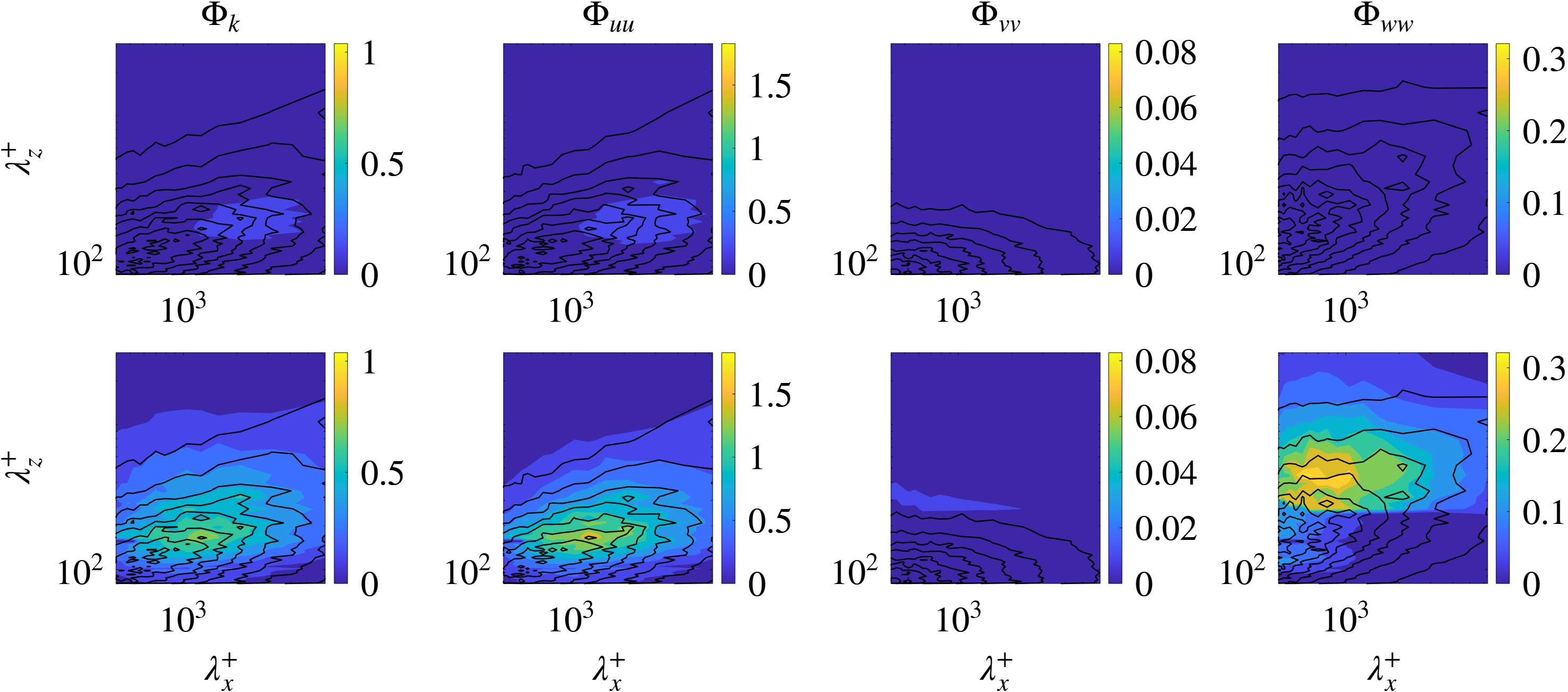}
        \label{fig:ret950_psd_8modes_yplus15}
    \caption{Premultiplied spectra at $\Rey_{\tau}\approx1000$ and $y^+\approx15$ for projections onto an average of 8 eigenvalue-ranked controllability modes per wavenumber pair. In each subfigure, the upper row corresponds to modes computed without the eddy viscosity profile, whereas the lower row corresponds to modes computed with the Cess eddy viscosity profile. From left to right, the columns show the $\Phi_k$, $\Phi_{uu}$, $\Phi_{vv}$, and $\Phi_{ww}$ spectra, respectively. Overlaid contours indicate the corresponding DNS reference spectra.}

    \label{fig:ret950_psd_ranked_yplus15}
\end{figure}

\begin{figure}[htb!]
    \centering
        \includegraphics[width=0.95\textwidth]
        {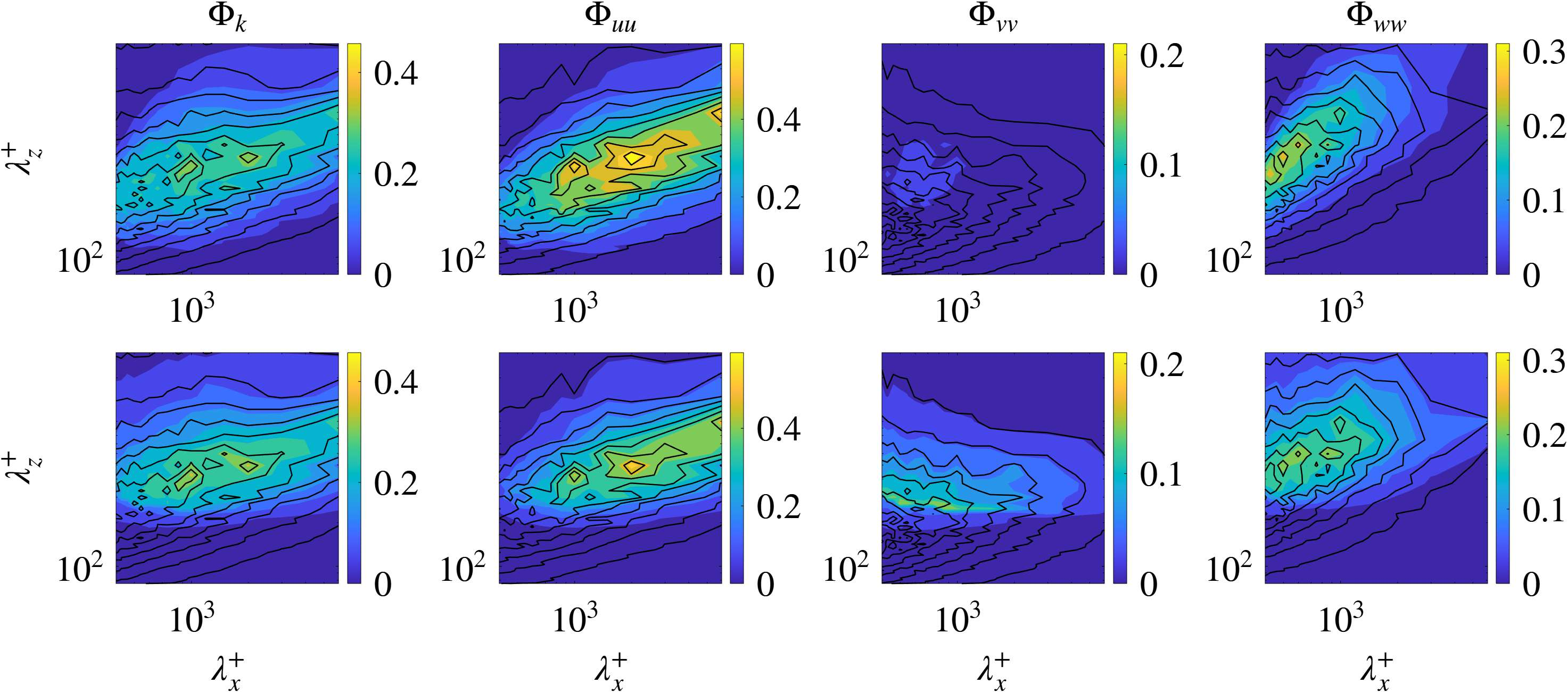}
        \label{fig:ret950_psd_16modes_yplus100}

    \caption{Premultiplied spectra at $\Rey_{\tau}\approx1000$ and $y^+\approx100$ for projections onto an average of 8 eigenvalue-ranked controllability modes per wavenumber pair. In each subfigure, the upper row corresponds to modes computed without the eddy viscosity profile, whereas the lower row corresponds to modes computed with the Cess eddy viscosity profile. From left to right, the columns show the $\Phi_k$, $\Phi_{uu}$, $\Phi_{vv}$, and $\Phi_{ww}$ spectra, respectively. Overlaid contours indicate the corresponding DNS reference spectra.}

    \label{fig:ret950_psd_ranked_yplus100}
\end{figure}

\begin{figure}[htb!]
    \centering
        \includegraphics[width=0.95\textwidth]
        {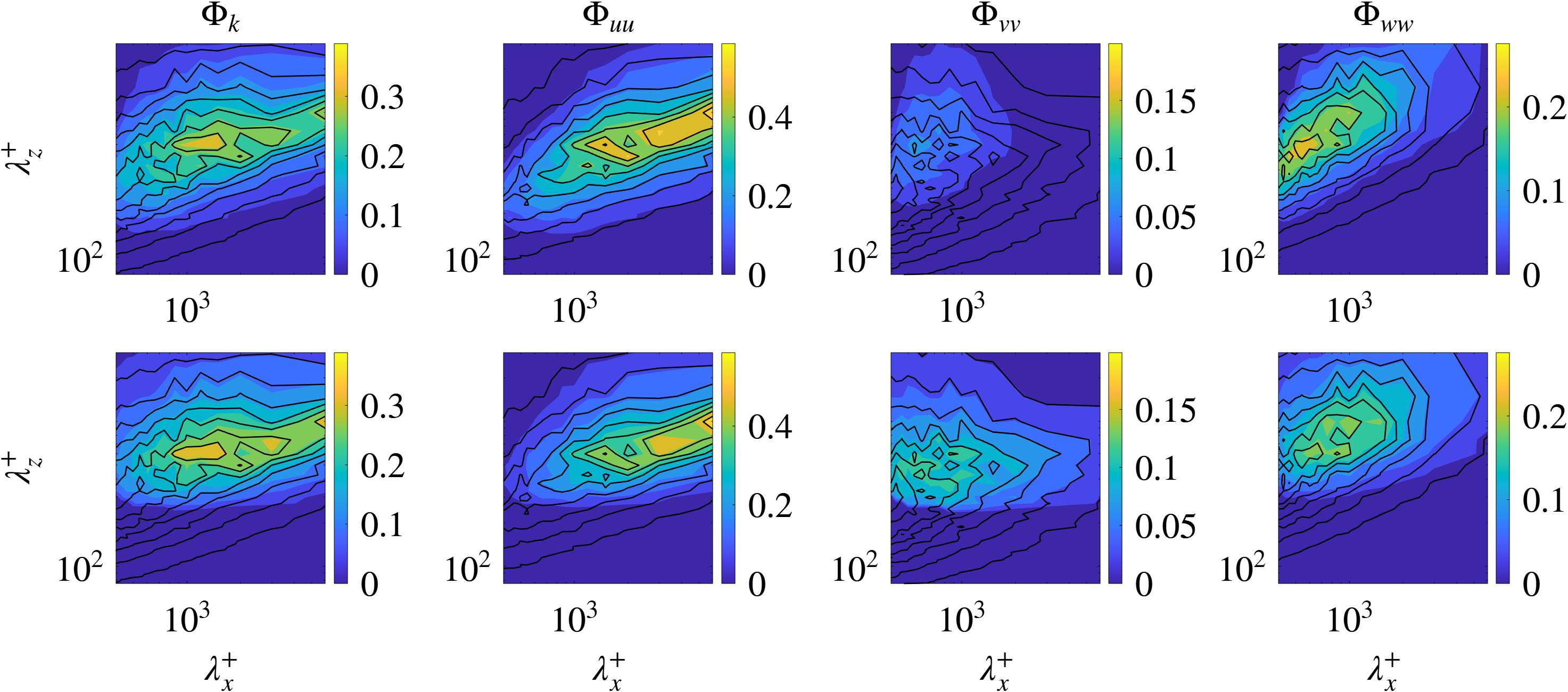}
        \label{fig:ret950_psd_16modes_yplus200}
    \caption{Premultiplied spectra at $\Rey_{\tau}\approx1000$ and $y^+\approx200$ for projections onto an average of 8 eigenvalue-ranked controllability modes per wavenumber pair. In each subfigure, the upper row corresponds to modes computed without the eddy viscosity profile, whereas the lower row corresponds to modes computed with the Cess eddy viscosity profile. From left to right, the columns show the $\Phi_k$, $\Phi_{uu}$, $\Phi_{vv}$, and $\Phi_{ww}$ spectra, respectively. Overlaid contours indicate the corresponding DNS reference spectra.}

    \label{fig:ret950_psd_ranked_yplus200}
\end{figure}

The wall-normal-resolved spectra at $\Rey_\tau\approx1000$, Figures~\ref{fig:ret950_psd_ranked_yplus15}--\ref{fig:ret950_psd_ranked_yplus200}, confirm that the effect of the Cess profile remains strongly dependent on wall-normal location and velocity component. Near the wall, the Cess-based modes recover more of the energetic regions of the DNS. At $y^+\approx15$, the integrated spectral error for the streamwise component decreases from $67.5\%$ with molecular viscosity to $4.9\%$ with the Cess profile, for $\overline{n}_m=8$. At $y^+\approx100$ and $200$, however, the molecular viscosity basis provides a more accurate representation of the streamwise component, whereas the Cess-based formulation retains its advantage for the wall-normal and spanwise components.

Figures~\ref{fig:ret180_wavespeed_NW} -\ref{fig:ret950_wavespeed_LE} show the normalized streamwise-velocity wave speed distributions for $\Rey_\tau\approx180$ and $1000$, respectively. At $\Rey_\tau\approx180$, the Cess-based reconstruction more accurately reproduces the DNS wave-speed localization for the near-wall wavelength pair. For the larger-scale pair, both bases perform similarly, although the molecular-viscosity basis shows a slight advantage at low mode counts.

At $\Rey_\tau\approx1000$, the distinction between the two formulations is more pronounced for the near-wall pair. The Cess-based reconstruction recovers the DNS localization in $(y^+,c^+)$ with fewer retained modes, whereas the molecular viscosity basis remains extended towards larger wall-normal positions and phase speeds. For the larger-scale pair, neither formulation reproduces the DNS localization accurately at the smallest basis sizes: the molecular viscosity reconstruction extends towards larger wall-normal positions, while the Cess-based reconstruction places a portion of the dominant region closer to the wall. These discrepancies decrease as the basis is enlarged.

\begin{figure}[htb!]
    \centering
    \includegraphics[width=0.85\textwidth]{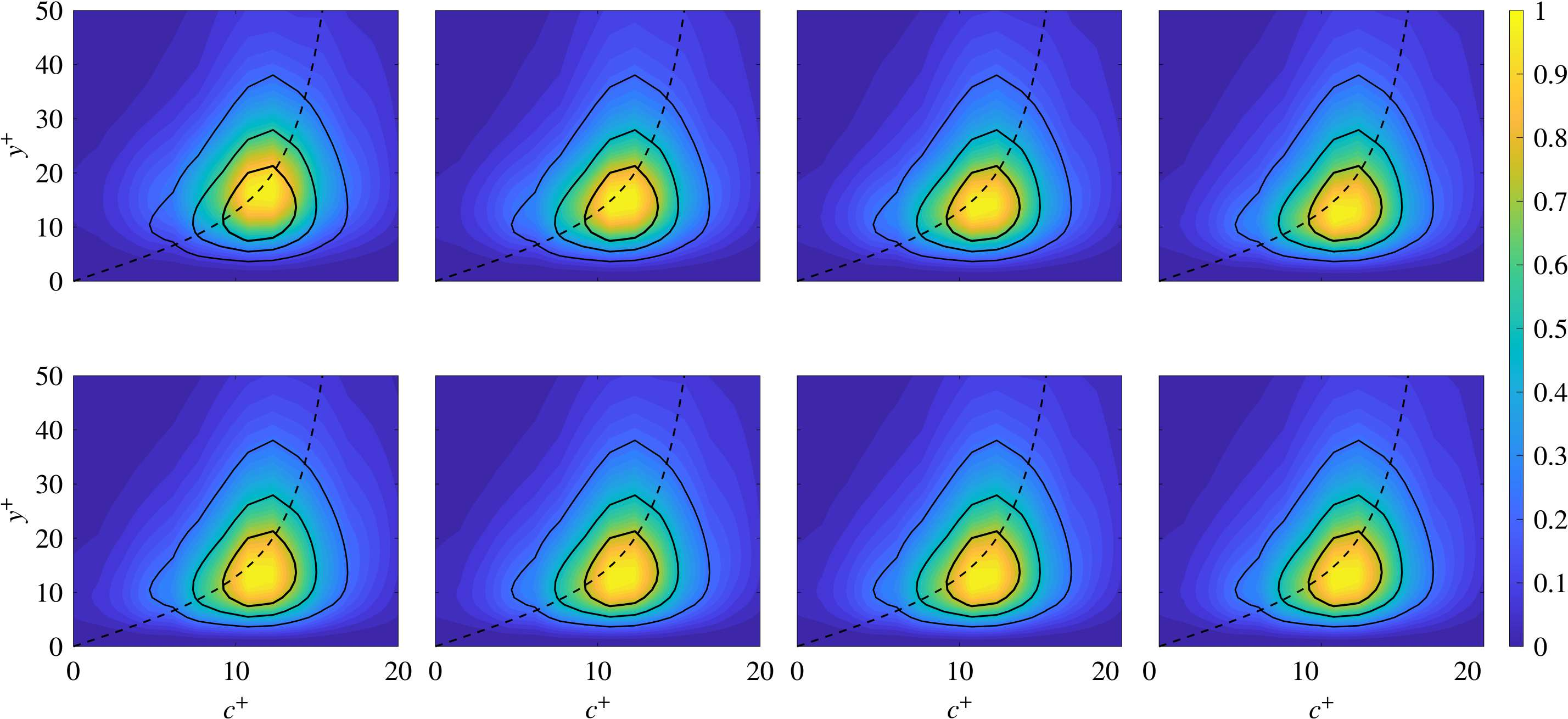}
    \caption{
    Normalized streamwise-velocity wave speed distributions at $\Rey_{\tau}\approx180$ for the representative near-wall wavelength pair. The upper row corresponds to the molecular viscosity basis and the lower row to the Cess-based basis. Solid black contours indicate the DNS reference at $25\%$, $50\%$ and $75\%$ levels, while the reconstructed distributions are obtained from the molecular viscosity and Cess-based controllability bases. From left to right, the number of retained modes at the selected wavenumber pair increases as $n_m$ = 8, 16, 32 and 64 modes per wavenumber pair, respectively. The dashed curve represents the turbulent mean velocity profile $U^+(y^+)$.
    }
    \label{fig:ret180_wavespeed_NW}
\end{figure}

\begin{figure}[htb!]
    \centering
    \includegraphics[width=0.85\textwidth]{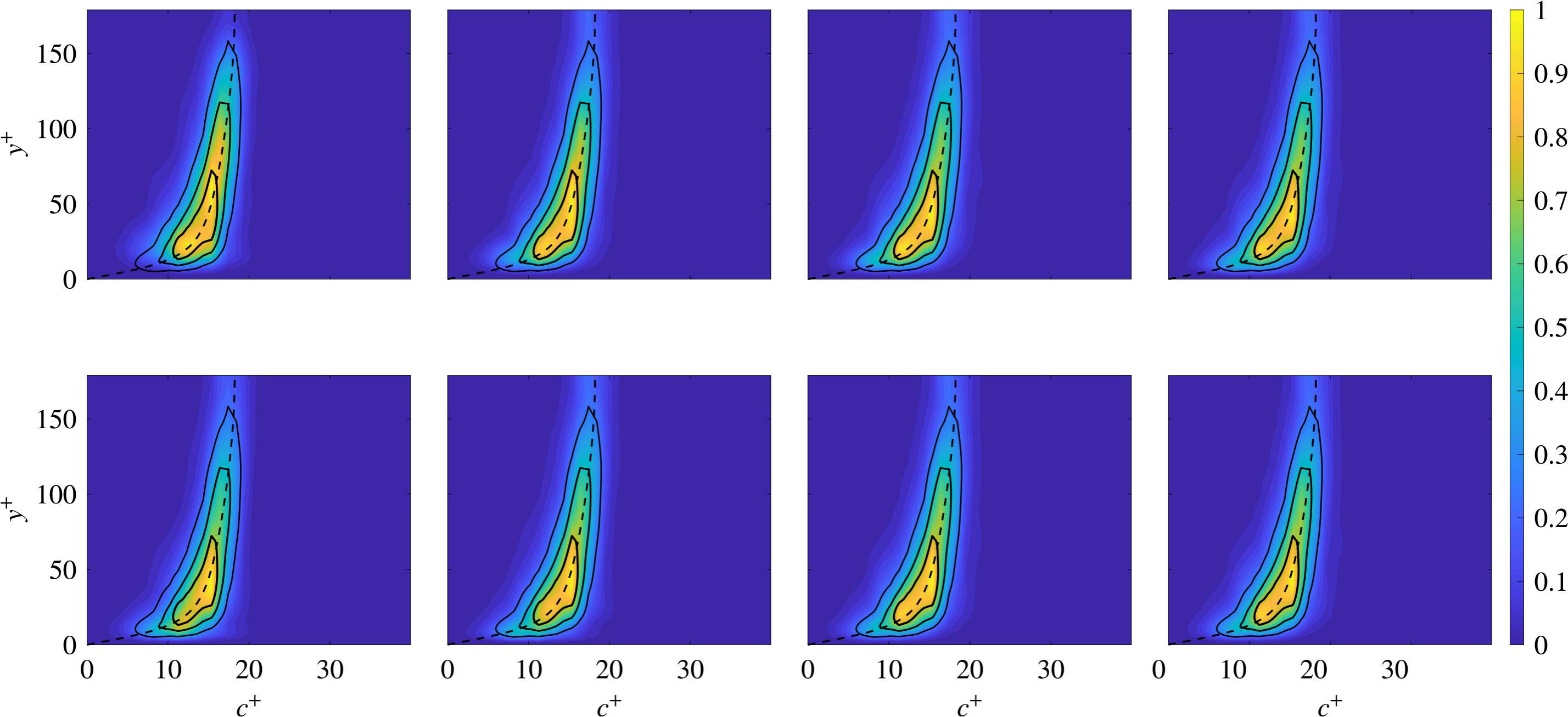}
    \caption{
    Normalized streamwise-velocity wave speed distributions at $\Rey_{\tau}\approx180$ for the representative larger-scale wavelength pair. The upper row corresponds to the molecular viscosity basis and the lower row to the Cess-based basis. Solid black contours indicate the DNS reference at $25\%$, $50\%$ and $75\%$ levels, while the reconstructed distributions are obtained from the molecular viscosity and Cess-based controllability bases. From left to right, the number of retained modes at the selected wavenumber pair increases as $n_m$ = 8, 16, 32 and 64 modes per wavenumber pair, respectively. The dashed curve represents the turbulent mean velocity profile $U^+(y^+)$.
    }
    \label{fig:ret180_wavespeed_LE}
\end{figure}

\begin{figure}[htb!]
    \centering
    \includegraphics[width=0.85\textwidth]{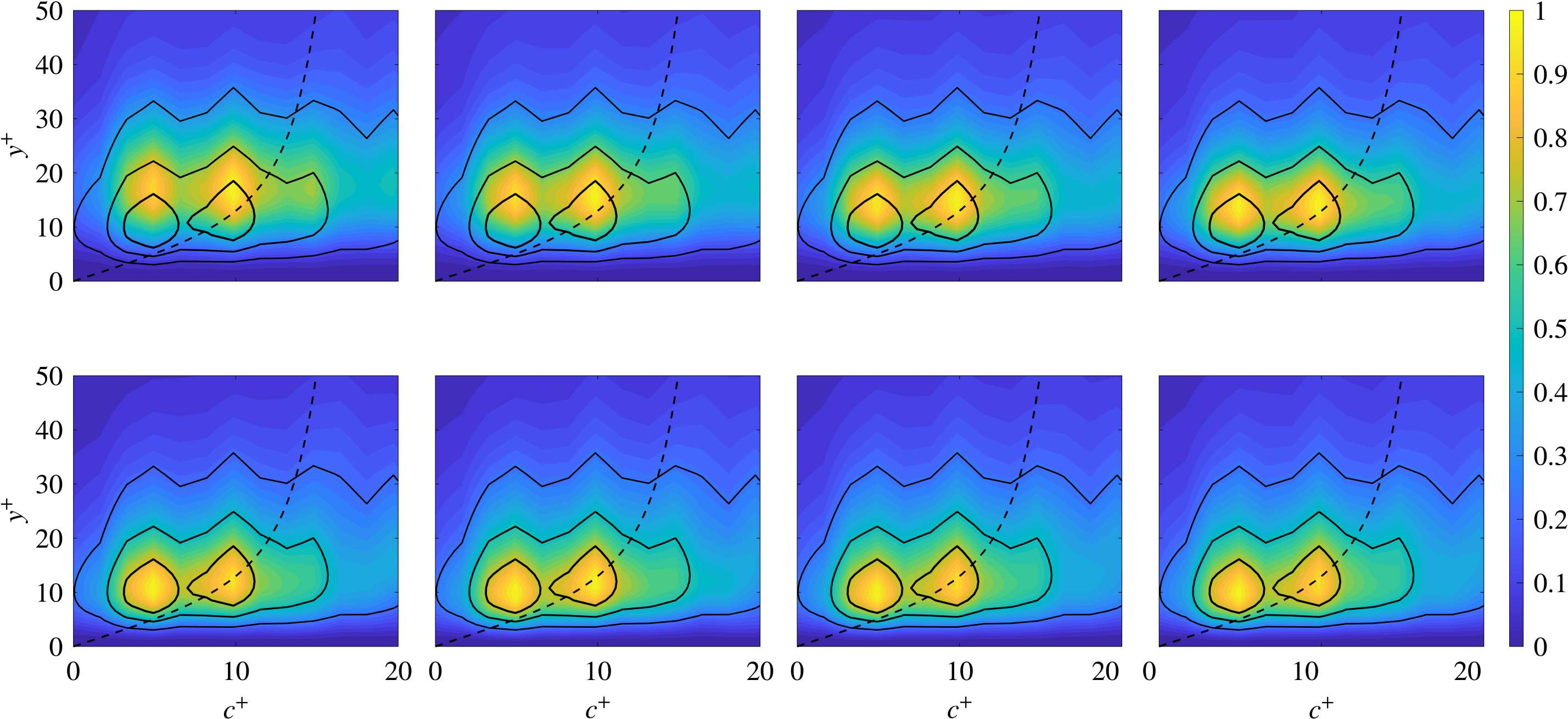}
    \caption{
    Normalized streamwise-velocity wave speed distributions at $\Rey_{\tau}\approx1000$ for the representative near-wall wavelength pair. The upper row corresponds to the molecular viscosity basis and the lower row to the Cess-based basis. Solid black contours indicate the DNS reference at $25\%$, $50\%$ and $75\%$ levels, while the reconstructed distributions are obtained from the molecular viscosity and Cess-based controllability bases. From left to right, the number of retained modes at the selected wavenumber pair increases as $n_m$ = 8, 16, 32 and 64 modes per wavenumber pair, respectively. The dashed curve represents the turbulent mean velocity profile $U^+(y^+)$.
    }
    \label{fig:ret950_wavespeed_NW}
\end{figure}

\begin{figure}[htb!]
    \centering
    \includegraphics[width=0.85\textwidth]{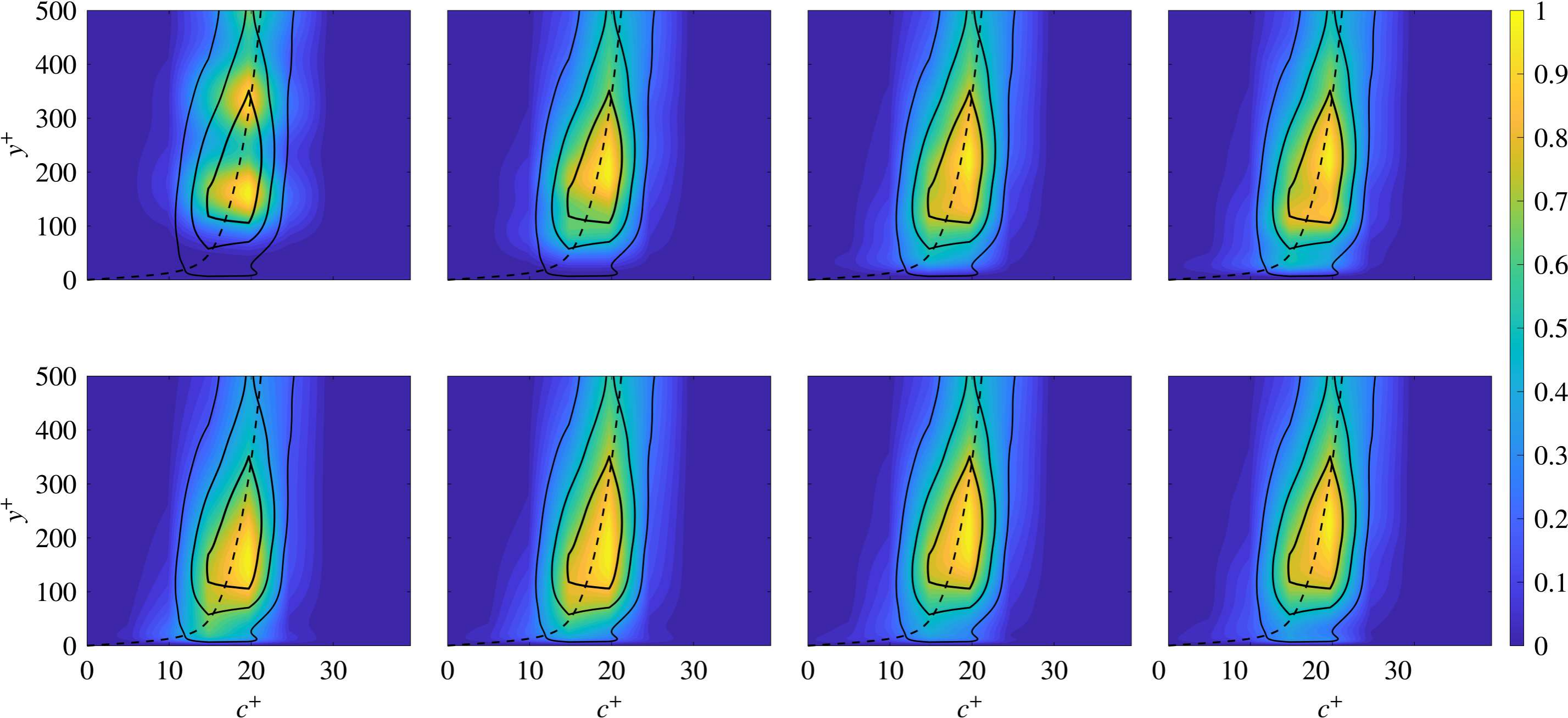}
    \caption{
    Normalized streamwise-velocity wave speed distributions at $\Rey_{\tau}\approx1000$ for the representative larger-scale wavelength pair. The upper row corresponds to the molecular viscosity basis and the lower row to the Cess-based basis. Solid black contours indicate the DNS reference at $25\%$, $50\%$ and $75\%$ levels, while the reconstructed distributions are obtained from the molecular viscosity and Cess-based controllability bases. From left to right, the number of retained modes at the selected wavenumber pair increases as $n_m$ = 8, 16, 32 and 64 modes per wavenumber pair, respectively. The dashed curve represents the turbulent mean velocity profile $U^+(y^+)$.
    }
    \label{fig:ret950_wavespeed_LE}
\end{figure}

Figures~\ref{fig:ret180_modes_distrib} and \ref{fig:ret950_modes_distrib} show the distribution of globally selected controllability modes at $\Rey_\tau\approx180$ and $1000$. Both Reynolds-number cases exhibit the same qualitative reorganization identified at $\Rey_\tau\approx550$: inclusion of the Cess profile shifts a larger fraction of the globally selected modes towards wavenumber pairs that overlap the energetic regions of the DNS spectrum. The persistence of this pattern across the three Reynolds-numbers indicates that the spanwise-scale reorganization of the global controllability hierarchy is not restricted to the intermediate-Reynolds-number case examined in the main text.

\begin{figure}[htb!]
    \centering
    \includegraphics[width=0.99\textwidth]
    {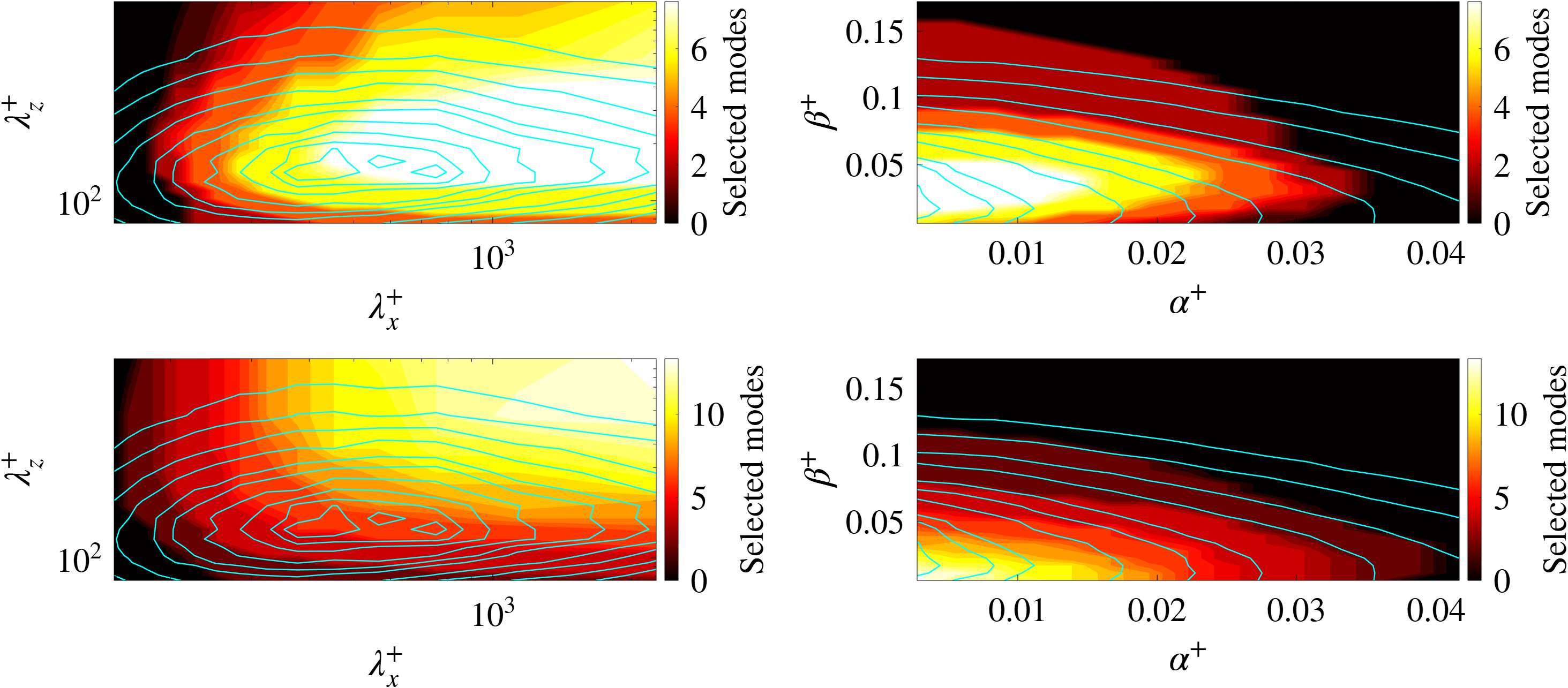}
    \label{fig:ret180_2modes_distribution}
    \caption{
    Distribution of globally selected controllability modes at $\Rey_{\tau}\approx180$ with an average of 2 modes per wavenumber pair. The upper row corresponds to the molecular viscosity basis and the lower row to the Cess-based basis. The left column shows the mode-count distribution in $(\lambda_x^+,\lambda_z^+)$ coordinates together with contours of the wall-normal-integrated premultiplied DNS TKE spectrum, whereas the right column shows the corresponding distribution in $(\alpha^+,\beta^+)$ coordinates together with the non-premultiplied DNS TKE spectrum.
    }

    \label{fig:ret180_modes_distrib}
\end{figure}

\begin{figure}[htb!]
    \centering
    \includegraphics[width=0.99\textwidth]
    {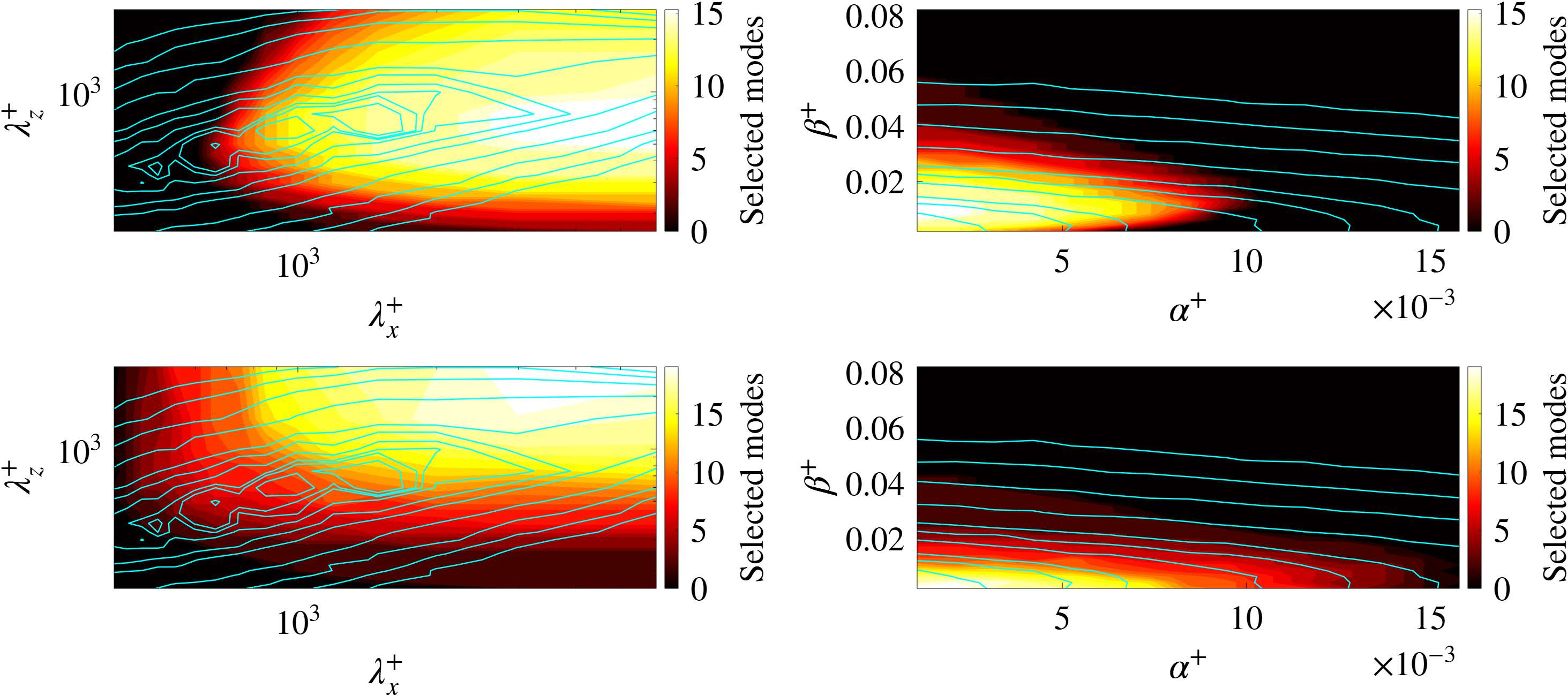}
    \label{fig:ret950_2modes_distribution}
    \caption{
    Distribution of globally selected controllability modes at $\Rey_{\tau}\approx1000$ with an average of 2 modes per wavenumber pair. The upper row corresponds to the molecular viscosity basis and the lower row to the Cess-based basis. The left column shows the mode-count distribution in $(\lambda_x^+,\lambda_z^+)$ coordinates together with contours of the wall-normal-integrated premultiplied DNS TKE spectrum, whereas the right column shows the corresponding distribution in $(\alpha^+,\beta^+)$ coordinates together with the non-premultiplied DNS TKE spectrum.
    }

    \label{fig:ret950_modes_distrib}
\end{figure}

\end{appen}\clearpage

\bibliographystyle{jfm}
\bibliography{jfm}

\end{document}